\documentclass[pdflatex,sn-mathphys-num]{sn-jnl}

\usepackage{graphicx}%
\usepackage{multirow}%
\usepackage{amsmath,amssymb,amsfonts}%
\usepackage{amsthm}%
\usepackage{mathrsfs}%
\usepackage[title]{appendix}%
\usepackage{xcolor}%
\usepackage{textcomp}%
\usepackage{manyfoot}%
\usepackage{booktabs}%
\usepackage{algorithm}%
\usepackage{algorithmicx}%
\usepackage{algpseudocode}%
\usepackage{listings}%
\usepackage{threeparttable}%
\usepackage{rotating}%
\usepackage{caption}%
\usepackage{float}%
\usepackage{bm}%

\newcommand{\msun}{M_\odot}

\newcommand{\zsun}{Z_\odot}

\newcommand{\cc}{{\rm cm}^{-3}}

\newcommand{\msunyr}{M_\odot~{\rm yr}^{-1}}

\newcommand{\kms}{{\rm km~s}^{-1}}

\newcommand{\K}{{\rm K}}
\newcommand{\beq}{\begin{equation}}
\newcommand{\eeq}{\end{equation}}

\newcommand{\GN}{GN-28074}
\newcommand{\GLIMPSE}{GLIMPSE-17775}
\newcommand{\Egg}{J1025+1402}

\newcommand{\sourcenumber}{two}

\theoremstyle{thmstyleone}%
\theoremstyle{thmstyletwo}%

\theoremstyle{thmstylethree}%

\begin{document}

\title[]{Iron before its time: prompt Type Ia supernova enrichment in rapidly growing black hole hosts}


\author*[1]{\fnm{Kohei} \sur{Inayoshi}}\email{inayoshi@pku.edu.cn}
\author[2,3,4]{\fnm{Takumi} \sur{Tanaka}}
\author[5]{\fnm{Hollis} \sur{Akins}}
\author[6]{\fnm{Yuichi} \sur{Harikane}}
\author[7,8]{\fnm{Seiji} \sur{Fujimoto}}
\author[9]{\fnm{Mitsuru} \sur{Kokubo}}
\author[2,10]{\fnm{Masafusa} \sur{Onoue}}
\author[11]{\fnm{Changhao} \sur{Chen}}
\author[7]{\fnm{Qinyue} \sur{Fei}}
\author[1,11]{\fnm{Luis} C. \sur{Ho}}
\author[1]{\fnm{Atsushi} \sur{Hoshi}}
\author[1,11]{\fnm{Linhua} \sur{Jiang}}
\author[12]{\fnm{Xiaojing} \sur{Lin}}
\author[11]{\fnm{Zijian} \sur{Zhang}}
\author[13]{\fnm{Naomi} \sur{Carl}}
\author[13]{\fnm{Caitlin} M. \sur{Casey}}
\author[14]{\fnm{Xuheng} \sur{Ding}}
\author[15]{\fnm{Andreas} L. \sur{Faisst}}
\author[2,3,4,16]{\fnm{John} D.\sur{Silverman}}
\author[17]{\fnm{Jeyhan} \sur{Kartaltepe}}
\author[18]{\fnm{Vasily} \sur{Kokorev}}
\author[19,20]{\fnm{Sune} \sur{Toft}}

\affil*[1]{Kavli Institute for Astronomy and Astrophysics, Peking University, Beijing 100871, China}

\affil[2]{Kavli Institute for the Physics and Mathematics of the Universe (WPI), The University of Tokyo Institutes for Advanced Study, The University of Tokyo, Kashiwa, Chiba 277-8583, Japan}
\affil[3]{Department of Astronomy, Graduate School of Science, The University of Tokyo, 7-3-1 Hongo, Bunkyo-ku, Tokyo 113-0033, Japan}
\affil[4]{Center for Data-Driven Discovery, Kavli IPMU (WPI), UTIAS, The University of Tokyo, Kashiwa, Chiba 277-8583, Japan}

\affil[5]{Department of Astrophysical Sciences, Princeton University, 4 Ivy Lane, Princeton, NJ 08544, USA}

\affil[6]{Department of Astronomy, Graduate School of Science, Kyoto University, Kitashirakawa-Oiwakecho, Sakyo-ku, Kyoto 606-8502, Japan}

\affil[7]{David A. Dunlap Department of Astronomy and Astrophysics, University of Toronto, 50 St. George Street, Toronto, Ontario, M5S 3H4, Canada}
\affil[8]{Dunlap Institute for Astronomy and Astrophysics, 50 St. George Street, Toronto, Ontario, M5S 3H4, Canada}

\affil[9]{Department of Liberal Arts, Tokyo University of Technology, 5-23-22 Kamata, Ota-ku, Tokyo 144-8535, Japan
}

\affil[10]{Waseda Institute for Advanced Study (WIAS), Waseda University, 1-21-1, Nishi-Waseda, Shinjuku, Tokyo 169-0051, Japan}

\affil[11]{Department of Astronomy, School of Physics, Peking University, Beijing 100871, People’s Republic of China}

\affil[12]{Department of Astronomy, Tsinghua University, Beijing 100084, People’s Republic of China}

\affil[13]{University of California, Santa Barbara, CA 93106, USA}

\affil[14]{School of Physics and Technology, Wuhan University, Wuhan 430072, China}

\affil[15]{IPAC, California Institute of Technology, 1200 E. California Blvd. Pasadena, CA 91125, USA}

\affil[16]{Center for Astrophysical Sciences, Department of Physics \& Astronomy, Johns Hopkins University, Baltimore, MD 21218, USA}

\affil[17]{Laboratory for Multiwavelength Astrophysics, School of Physics and Astronomy, Rochester Institute of Technology, 84 Lomb Memorial Drive,
Rochester, NY 14623, USA}

\affil[18]{Department of Astronomy, The University of Texas at Austin, Austin, TX, USA }

\affil[19]{Cosmic Dawn Center (DAWN), Denmark}
\affil[20]{Niels Bohr Institute, University of Copenhagen, Jagtvej 128, DK2200 Copenhagen N, Denmark}

\abstract{The JWST has uncovered a population of compact, abundant, high-redshift sources, 
known as little red dots (LRDs), likely associated with fast-growing black holes in small developing galaxies.
Understanding their assembly is key to revealing the early coevolution of black holes and galaxies, 
but their faint and compact host galaxies are difficult to study directly.
Chemical enrichment instead offers a unique probe of their stellar populations and assembly histories.
In particular, the substantial iron enrichment observed in LRDs could arise from either Type~Ia supernovae (SNe), 
implying prior star formation and delayed enrichment, or pair-instability supernovae (PISNe), pointing to a massive, young stellar population.
The stable nickel-to-iron ratio is a powerful tool to distinguish the enrichment processes, as Type~Ia SNe produce significantly more stable nickel relative to iron than PISNe.
Here we report the first simultaneous detections of [Fe~{\sc ii}]$\lambda7155$ and [Ni~{\sc ii}]$\lambda7379$ 
in \sourcenumber\ individual LRDs at $2<z<4$,
yielding [Ni/Fe] abundance ratios consistent with Type-Ia enrichment.
We further detect both lines in a stacked spectrum of an independent LRD sample at $4<z<6$, 
extending this abundance pattern across the broader LRD population to the higher redshifts.
A similar [Ni/Fe] abundance ratio is also found in a local LRD analog.
These measurements imply that star formation in LRD host galaxies began sufficiently early for Type Ia SNe to contribute 
by the observed epochs, linking the chemical enrichment of LRDs to the formation environments of massive black hole seeds.}


\maketitle

\section{Introduction}\label{sec1}
The origin of elements and their evolution across cosmic time are fundamental questions 
in understanding the formation and evolution of galaxies. 
After the Big Bang, the Universe consisted almost entirely of hydrogen and helium. 
The formation and death of the first generations of stars subsequently enriched the interstellar medium 
with heavy elements \cite{Tornatore_2007,Greif_2010,Bromm_Yoshida_2011}, 
establishing the chemical environment that regulates gas cooling, star formation, and black hole growth.

Iron-group elements provide a unique record of cosmic chemical evolution. 
Elements synthesized by helium nuclei capture ($\alpha$-elements, such as oxygen and magnesium) are 
predominantly produced by massive stars and released through core-collapse supernovae (CCSNe) on short timescales, 
whereas iron is primarily synthesized in thermonuclear explosions of white dwarfs (WD), known as Type Ia SNe on long timescales. 
Therefore, abundance ratios between iron-group elements and $\alpha$-elements have long been used as a ``chemical clock" 
to trace the star formation history and the delay times of different supernova populations \cite{Tinsley_1979,Matteucci_1986,Kobayashi_2020}.
However, interpreting these abundance patterns in the early Universe is challenging, as the relative contributions of 
different supernova channels, particularly the onset of Type~Ia SNe, remain poorly constrained at high redshifts \cite{Mannucci_2006}.

The James Webb Space Telescope (JWST) has revealed a population of previously unknown active galactic nuclei (AGN) in the early Universe, 
known as little red dots (LRDs)\cite{Matthee_2024,Greene_2024,Kocevski_2025}.
They exhibit several remarkable characteristics, including compact morphologies, UV-to-optical V-shape continuum spectra, and 
broad Balmer emission lines that indicate the presence of accreting black holes.
Despite their AGN-like signatures, the weakness of X-rays, hot dust emission, and radio jet activity makes LRDs distinct from typical quasars
\cite{Akins_2025,Maiolino_2025,Setton_2025b,Mazzolari_2026,Inayoshi_Ho_2026}.
These properties suggest that LRDs represent a different phase of black hole growth, possibly occurring in a unique gas and dust environment 
during the early stages of galaxy evolution \cite{Inayoshi_2025a}.

\section{Constraints on the origin of Fe-enrichment in LRDs}

A striking feature of LRD spectra is the presence of numerous Fe~{\sc ii} emission lines spanning a wide wavelength range \citep{Labbe_2024b,Kokorev_2026a,Torralba_2026,Lin_2026}.
The Fe~{\sc ii}(UV)/Mg~{\sc ii} emission-line ratio, widely used as a chemical tracer of high-redshift quasars \cite{Mazzucchelli_2017,Onoue_2020}, 
is unusually high in LRDs \citep{Labbe_2024b,Perez-Gonzalez_2026,Ando_2026}, 
together with high equivalent widths of both permitted- and forbidden Fe~{\sc ii} lines across the UV and optical wavelengths.
These physical quantities are comparable to those observed in quasars, suggesting that LRDs are chemically mature and have experienced substantial iron enrichment relative to $\alpha$-elements.
Such iron enrichment has been attributed to either (1) Type~Ia SNe from early stellar population with characteristic delay times or 
(2) pair-instability supernovae (PISNe) from young, massive stellar population.
However, the contribution of Type~Ia SNe has often been neglected or underestimated in the high-redshift Universe because of 
their delayed nature of enrichment since star formation.
Thus, the origin of the iron excess remains unclear, yet understanding its dominant enrichment channel gives a key to reconstructing 
the assembly history of proto-LRD host galaxies.

\begin{figure}[t!]
\centering
\includegraphics[width=0.9\textwidth]{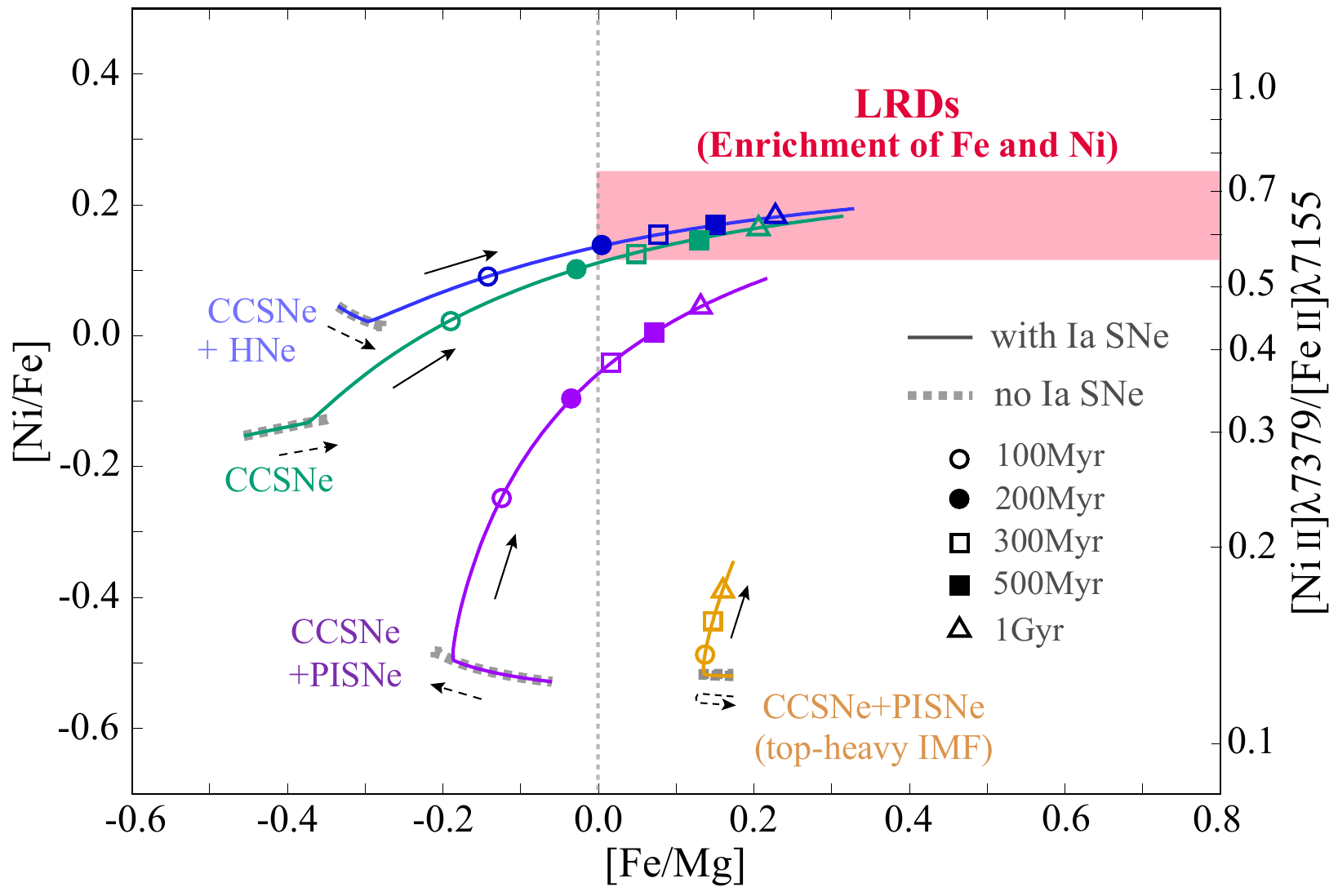}
\caption{Evolution of the [Fe/Mg] and [Ni/Fe] abundance ratios predicted by the semi-analytic model
adopting nucleosynthetic yields of Type~Ia SNe, CCSNe, HNe, and PISNe.
Each branch represents a different combination of supernova channels without Type~Ia SNe (gray dotted) or 
with Type~Ia SNe following power-law delay-time distributions with $\eta=1.1$ and $\tau_{\rm min}=40~{\rm Myr}$ (colored solid).
The elapsed times since the starburst are indicated along the evolutionary tracks.
The shaded region represents the high [Fe/Mg] ratios ($\gtrsim 0$) inferred from the Fe~{\sc ii}/Mg~{\sc ii} flux ratios observed in LRDs \cite{Ando_2026} 
and the [Ni/Fe] range corresponding to the observed [Ni~{\sc ii}]$\lambda7379$/[Fe~{\sc ii}]$\lambda7155$ flux ratios of $\simeq 0.55$--$0.75$ 
measured in this work.
These high abundance ratios can be simultaneously reproduced only by models including Type~Ia SNe.
}
\label{fig:FeMgNi_evo}
\end{figure}

Figure~\ref{fig:FeMgNi_evo} shows the abundance evolution predicted by our semi-analytic chemical evolution model 
(see Methods) for different combinations of supernova channels, including normal CCSNe, 
hypernovae (HNe), PISNe, and Type~Ia SNe. 
The model adopts a Salpeter initial mass function (IMF), weighting the contributions from stars of different masses 
according to their star-formation history and subsequent explosions. 
The yield models for individual supernovae are summarized in Methods.
As a reference, we present ${\rm [Fe/Mg]}>0$, as inferred from the high Fe~{\sc ii}/Mg~{\sc ii} flux ratios 
measured in high-redshift quasars \cite{Verner_2003,Sameshima_2017,Sarkar_2021} (see more details in Methods).
The high iron enrichment observed in LRDs cannot be reproduced by normal CCSNe, HNe, or even PISNe for a standard Salpeter IMF.
It requires either (1) an additional contribution from Type~Ia SNe with delay enrichment or (2) a substantially top-heavy IMF that produces enough massive PISNe.
However, [Fe/Mg] alone cannot distinguish the two enrichment pathways, motivating an additional diagnostic.

\begin{figure}[H]
\centering
\includegraphics[width=0.99\textwidth]{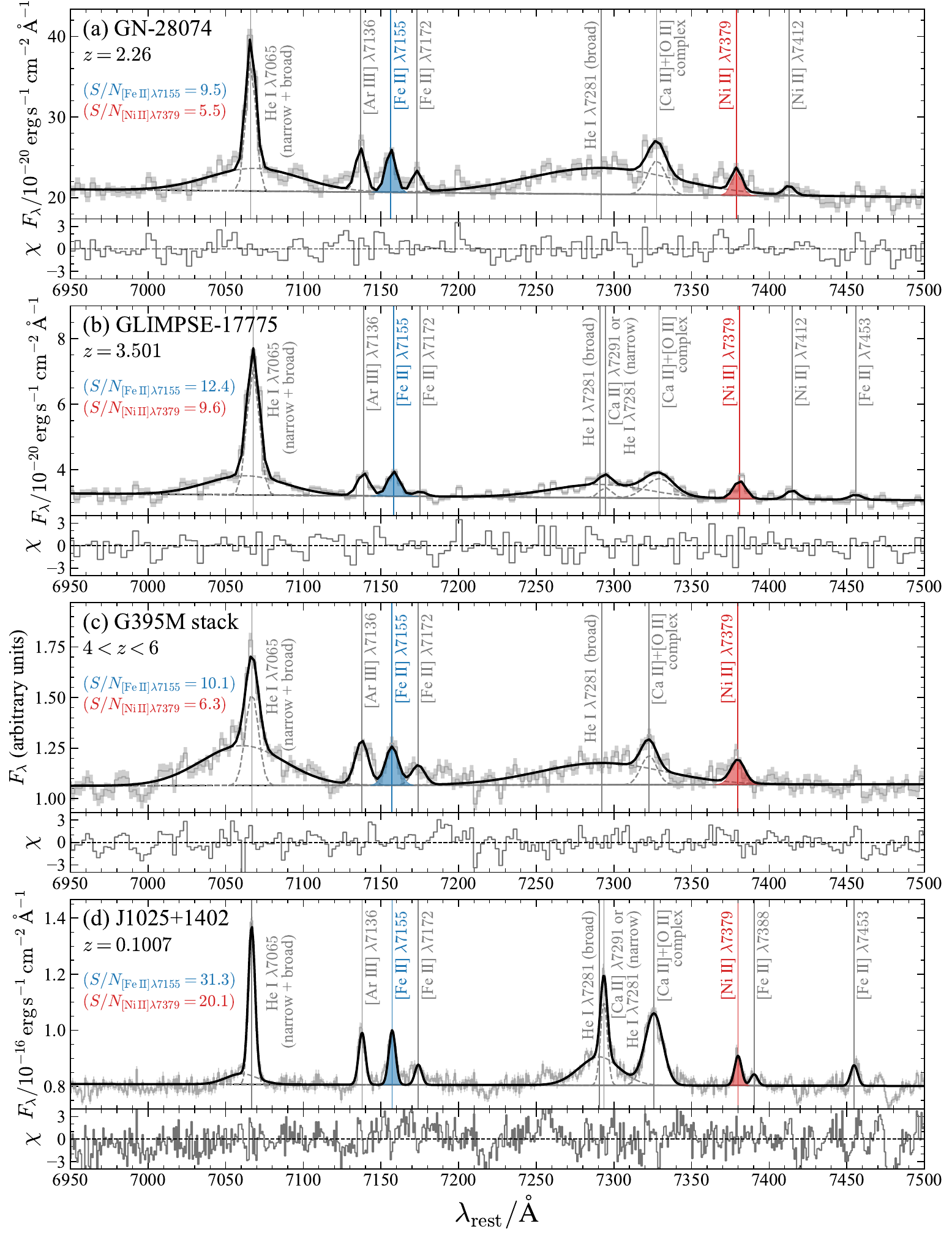}
\vspace{-1mm}
\caption{
(a and b) The JWST/NIRSpec medium grating (G235M and G395M) spectra of two LRDs (\GN\ at $z=2.26$ \cite{Juodzbalis_2024} and \GLIMPSE\ at $z=3.501$ \cite{Kokorev_2026a}, respectively).
(c) The JWST/NIRSpec G395M stacked spectrum of 70 LRDs at $4<z<6$.
(d) The LBT/MODS spectrum of \Egg\ at $z=0.1007$ \cite{Lin_2026}.
We overplot the best-fit model spectrum (black solid) and each emission-line component (gray dashed), assuming a common intrinsic FWHM for all narrow emission lines.
The two key emission lines to estimate [Ni/Fe], [Fe~{\sc ii}]$\lambda 7155$ and [Ni~{\sc ii}]$\lambda 7379$, are highlighted in blue and red, respectively.
}
\label{fig:spectra_shared}
\end{figure}

Stable nickel isotopes such as $^{58,60}$Ni provide such a diagnostic because their production is highly 
sensitive to the density and neutron excess of the explosion.
The high-density thermonuclear burning in Type~Ia SNe promotes efficient electron captures, producing substantial amounts of neutron-rich stable nickel.
In contrast, the lower-density burning in PISNe results in inefficient electron capture and leaves little stable nickel behind.
As a result, the two scenarios predict markedly different [Ni/Fe] ratio: $0\lesssim [{\rm Ni/Fe}]\lesssim 0.2$ for Type~Ia-dominated enrichment 
versus $[{\rm Ni/Fe}]\simeq -0.5$ for PISN-Fe enrichment without Type~Ia SNe.
This $\gtrsim 0.5$~dex separation in [Ni/Fe] makes it a powerful diagnostic of the iron enrichment channel in LRDs.
Importantly, the [Ni/Fe] and [Fe/Mg] ratios depend on the delay-time distribution ($\Phi_{\rm Ia}\propto \tau^{-\eta}$) 
and the yield model of Type~Ia SNe.
In Figure~\ref{fig:FeMgNi_evo}, we adopt a minimum delay time of $\tau_{\rm min}=40~{\rm Myr}$, 
slopes of $\eta=1.1$ and the Chandrasekhar-mass explosion model, N100 \cite{Seitenzahl_2013} (see more details in Methods).

\section{Nickel detection in LRD spectra}

The [Ni~{\sc ii}]$\lambda7379$/[Fe~{\sc ii}]$\lambda7155$ line flux ratio is an established diagnostic of iron-group
nucleosynthesis in supernovae \citep{Jerkstrand_2015,Maguire_2018}.
Yet, no [Ni~{\sc ii}]$\lambda7379$ detection has been reported in LRDs to date.

From our independent analysis of archival JWST/NIRSpec data, we have identified two LRDs with detections of both [Fe~{\sc ii}]$\lambda7155$ and [Ni~{\sc ii}]$\lambda7379$ emissions: a luminous LRD \GN\ at $z=2.26$ (``Rosetta Stone"; \cite{Juodzbalis_2024}) and a strongly lensed LRD \GLIMPSE\ at $z=3.5$ \citep{Kokorev_2026a}.
Their spectra clearly reveal both emission lines, as highlighted in Figure~\ref{fig:spectra_shared}~(a and b).
These are the only two LRDs at $2<z<4$ in the archival sample with robust detections of both lines, owing to their high luminosity ($M_{\rm UV}\simeq -20~{\rm mag}$ for GN-28074) and lensing magnification ($M_{\rm UV}=-17.27~{\rm mag}$ and $\mu=2.04$ for GLIMPSE-17775), respectively.
Despite the small sample size, the [Ni~{\sc ii}]$\lambda7379$ detections span a wide range of intrinsic luminosities, suggesting that the emission feature is not restricted to the brighter LRD population.

Due to the faintness of LRDs, detections of both [Fe~{\sc ii}]$\lambda7155$ and [Ni~{\sc ii}]$\lambda7379$ in individual sources are challenging at higher redshifts.
However, the number of spectroscopically confirmed LRDs increases by more than a factor of three toward higher redshifts \cite{Inayoshi_2025a,deGraaff_2025c}, allowing us to study the properties of the broader LRD population through spectral stacking.
Indeed, both [Fe~{\sc ii}]$\lambda7155$ and [Ni~{\sc ii}]$\lambda7379$ are also detected in a G395M stacked spectrum of an independent sample of 
$\sim 70$ LRDs at higher redshifts of $4<z<6$, as shown in Figure~\ref{fig:spectra_shared}~(c).

Moreover, we also identify both [Fe~{\sc ii}]$\lambda7155$ and [Ni~{\sc ii}]$\lambda7379$ in the Large Binocular Telescope (LBT) / Multi-Object Double Spectrographs (MODS) spectrum of a local LRD analogue \Egg\ at $z=0.1007$ (``The Egg''; \cite{Lin_2026}) with detection significance higher than in the higher-redshift samples described above, as shown in Figure~\ref{fig:spectra_shared}~(d).
The detection of [Fe~{\sc ii}]$\lambda7155$ and [Ni~{\sc ii}]$\lambda7379$ in multiple individual LRDs and an independent LRD stack indicates that 
these emission-line features are not peculiar to single sources but common among the LRD population across a wide redshift range.

The two emission lines arise under similar excitation and ionization conditions, making their flux ratio a clean diagnostic 
of the stable nickel-to-iron abundance ratio $N_{\rm Ni}/N_{\rm Fe}$ \citep{Jerkstrand_2015}.
The flux ratio is related to the abundance ratio as
\begin{equation}
    r\equiv \frac{I([{\rm Ni~II}]\lambda 7379)}{I([{\rm Fe~II}]\lambda 7155)}=4.9\left(\frac{N_{\rm Ni}}{N_{\rm Fe}}\right)\exp\left(\frac{3250~\K}{T_{\rm e}}\right),
    \label{eq:FeNi_convert}
\end{equation}
where $T_{\rm e}$ is the electron temperature\footnote{We note that the electron temperature is not necessarily the same as the photospheric temperature observed in the LRD optical continuum emission.}.
We here adopt a fiducial value of $T_{\rm e}\simeq 7000~\K$, estimated for the Fe-rich LRD GN-9771 from 
its optical [Fe~{\sc ii}] emission lines. 
With this reference temperature, the abundance ratio is given by ${\rm [Ni/Fe]} \simeq \log_{10}r+0.377$.
Within a relevant range of $T_{\rm e}\simeq 5000$--$8000~\K$, the flux-to-abundance conversion factor changes by 
less than $0.1$~dex.
The abundance ratio estimated from the line flux ratio is ${\rm [Ni/Fe]}=0.117$, $0.249$, $0.169$, and $0.128$ for GN-28074, GLIMPSE-17775, G395M stack, and J1025+1402, respectively (see Table~\ref{tab:line_fitting_shared}). 
Super-solar values of both [Ni/Fe] and [Fe/Mg] suggest Type~Ia SNe as the dominant chemical enrichment contributor in LRDs, and disfavor the PISN-enrichment scenario.

\begin{figure}[t]
\centering
\includegraphics[width=0.97\textwidth]{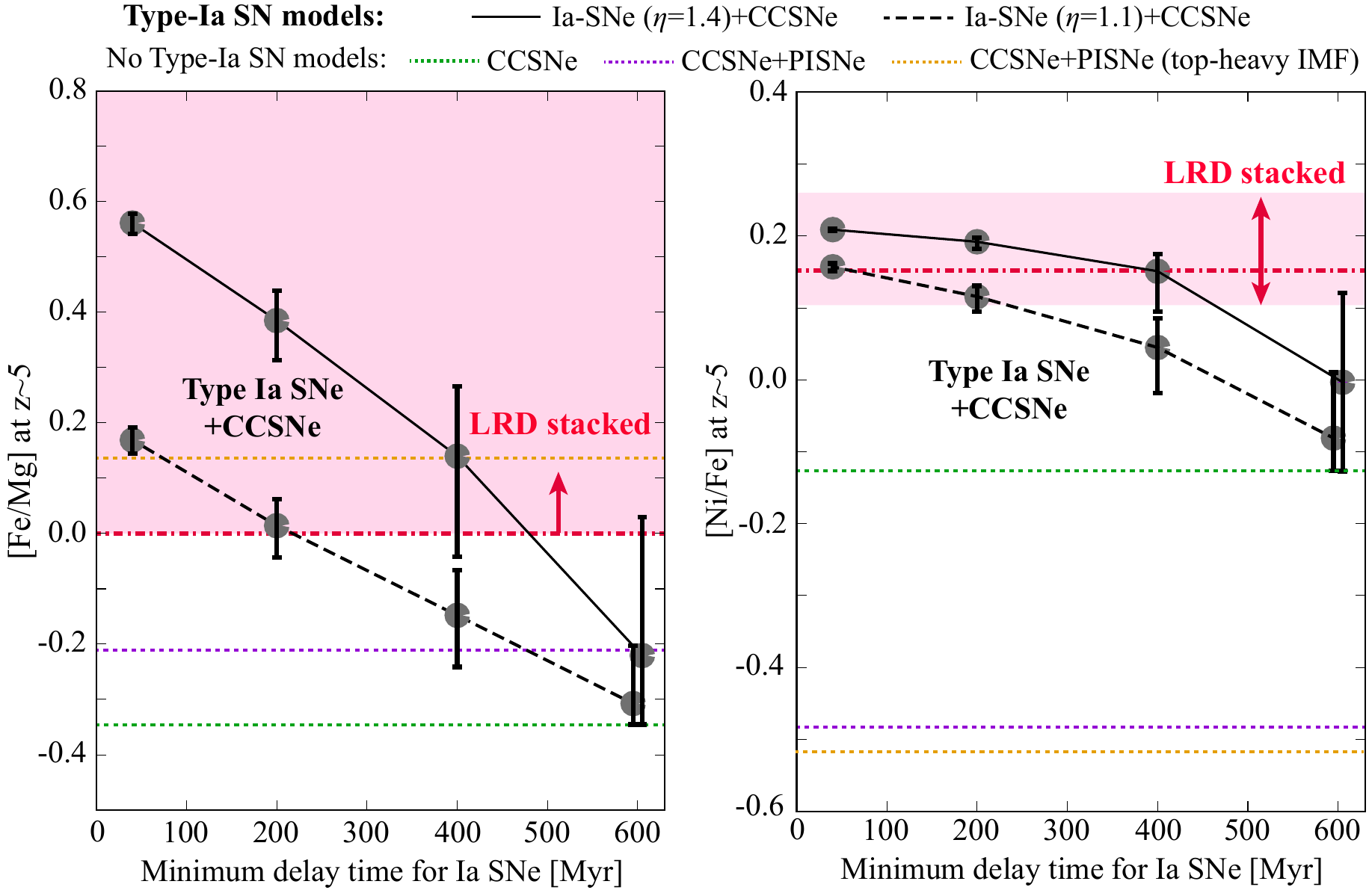}
\vspace{2mm}
\caption{[Fe/Mg] and [Ni/Fe] abundance ratios as a function of the minimum delay time for the onset of Type~Ia SNe.
The abundances are evaluated over a range of $z=5.0\pm0.5$ (circles with vertical bars).
The host galaxy is assumed to have undergone an earlier starburst begun at $z_{\rm form}= 10$.
Two models for the Type~Ia SN rate are adopted: $\eta=1.1$ (dashed) and $\eta=1.4$ (solid).
Dotted lines show the abundance ratios excluding Type~Ia SN yields for the CCSN model(black; $Z=\zsun$), 
the CCSN+PISN model (purple; $Z=0$), and the CCSN+PISN model with a top-heavy IMF (orange; $Z=0$).
The horizontal dotted-dashed lines indicate the abundance ratios estimated from the LRD stack spectra:
[Fe/Mg] from PRISM spectra \cite{Ando_2026} and [Ni/Fe] from the G395M stack (see Figure~\ref{fig:spectra_shared}).
}\label{fig:tau_dep}
\end{figure}

\section{Prompt Type Ia SNe in proto-LRD host galaxies}

The identification of Type~Ia SNe as the dominant source of iron enrichment raises a timescale problem.
Type~Ia SNe generally require the formation and evolution of WD binary systems, and have often been considered inefficient 
contributors to chemical enrichment in the early Universe because of their long delay times. 
However, observational and theoretical studies suggest that Type~Ia SNe arise from multiple progenitor channels 
with a broad distribution of delay times \cite{Mannucci_2006,Sullivan_2006}. 
A prompt Type~Ia SN population with minimum delay times of $\tau_{\rm min}\lesssim 100~{\rm Myr}$ may coexist 
with the commonly discussed long-delay population associated with the accumulated stellar mass and play a dominant role in early chemical enrichment \cite{Maiolino_2003}.

To investigate whether Type~Ia SNe can enrich the early Universe,
we use the galactic chemical evolution model described in Methods to calculate the abundance ratios
of [Fe/Mg] and [Ni/Fe] following a star formation episode at $z_{\rm form}= 10$. 
We consider the two different delay-time distribution models, $\Phi_{\rm Ia}(\tau)\propto \tau^{-\eta}$: 
a fiducial and a more rapidly declining model with $\eta=1.1$ and $1.4$, respectively.
For each model, we vary the minimum delay time over $40\leq \tau_{\rm min}/{\rm Myr}\leq 600$. 
Figure~\ref{fig:tau_dep} shows the resulting abundance ratios at $4.5\leq z\leq 5.5$, corresponding to the redshift 
range of the LRD stack, as a function of $\tau_{\rm min}$ for both delay-time distribution models.

The observed [Fe/Mg] and [Ni/Fe] ratios jointly constrain the contribution of Type~Ia SNe and their minimum delay time. 
First, the enrichment models without Type~Ia SNe cannot simultaneously reproduce the high [Fe/Mg] and [Ni/Fe] ratios 
observed in both individual LRDs and the stacked LRD spectrum.
Second, among the Type~Ia-dominated models, the [Fe/Mg] ratios inferred from the LRD stack spectrum
\cite{Ando_2026} can be reproduced if Type~Ia SNe contribute from
$\tau_{\rm min}\lesssim 100$--$400~{\rm Myr}$ at a sufficiently high SN rate.

For $\tau_{\star}\simeq \tau_{\rm min}\ll \tau_{\rm max}$, the Type~Ia SN rate in the source frame is approximately
\begin{align}
    R_{\rm Ia}
    &\simeq 0.05(\eta-1)~{\rm yr}^{-1}
    \left(\frac{A_{\rm Ia}}{5\times 10^{-3}~\msun^{-1}}\right)
    \left(\frac{M_\star}{10^9~\msun}\right)
     \left(\frac{\tau_{\rm min}}{100~{\rm Myr}}\right)^{\eta-1}
     \left(\frac{t}{100~{\rm Myr}}\right)^{-\eta}
\end{align}
\cite{Totani_2008,Hachisu_2008,Maoz_2014}, where $M_\star$ is the stellar mass of the host galaxy (see also Methods).
For a galaxy age of several hundred million years, the total number of Type~Ia SNe reaches
$N_{\rm Ia}\simeq A_{\rm Ia}M_\star [1-(t/\tau_{\rm min})^{1-\eta}]\sim \mathcal{O}(10^{5-6})$.
Assuming an iron yield of $\simeq0.6~\msun$ per event, the resulting iron mass relative to stellar mass is 
$M_{\rm Fe}/M_\star\sim(0.2-2)\times10^{-3}$. 
For an LRD host embedded in a rotating gas disk with mass $M_{\rm gas}\simeq5\times10^9~\msun
(f_{\rm d}/0.3)(T_{\rm vir}/10^6~\K)^{3/2}[(1+z)/10]^{-3/2}$ \citep{Inayoshi_2026b}, the mean iron abundance 
remains as low as $-1.7\lesssim{\rm [Fe/H]}\lesssim-0.7$ when assuming that the iron is mixed with
the gas reservoir without being ejected from the galaxy.
Therefore, such a large population of Type~Ia SNe can produce substantial iron enrichment relative 
to $\alpha$-elements without elevating the mean iron abundance of the host to the solar level.

\begin{figure}[t]
\centering
\includegraphics[width=0.80\textwidth]{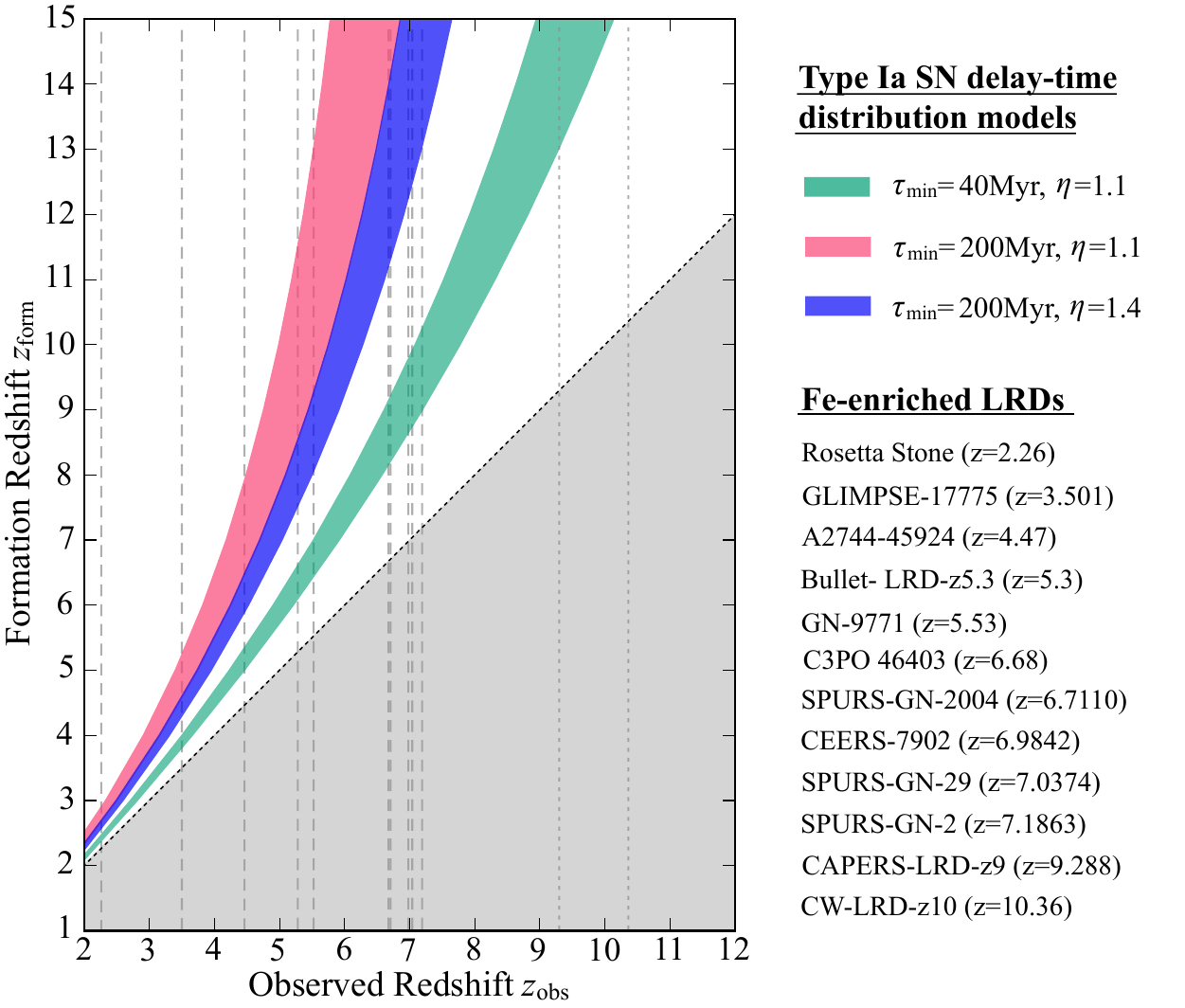}
\vspace{2mm}
\caption{Formation redshift ($z_{\rm form}$) of LRD hosts observed at $z_{\rm obs}$, inferred from 
the degrees of iron-enrichment by Type~Ia SNe for three different delay-time distributions (shaded regions).
For each $z_{\rm form}$, the corresponding range of $z_{\rm obs}$ is defined by the epochs at which 
20--30\% of the total number of Type~Ia SNe associated with the starburst have occurred and contributed 
to iron enrichment. 
The vertical dashed lines mark the observed redshifts of iron-enriched LRDs reported in the literature, while the dotted lines indicate the two most distant LRDs with tentative detections of iron emission
\cite{Juodzbalis_2024, Kokorev_2026a, Labbe_2024b,Tripodi_2025,Torralba_2026,D'Eugenio_2025,
Papovich_2026,Tang_2026,Taylor_2025b,Tanaka_2025}.
The intersections of these lines with the shaded regions indicate the corresponding estimates of $z_{\rm form}$.
}\label{fig:z_obs_form}
\end{figure}

The delay nature of Type~Ia SNe enables us to use iron enrichment as a chemical clock to probe the prior star formation activity in LRDs.
Figure~\ref{fig:z_obs_form} shows the inferred formation redshift ($z_{\rm form}$) of LRD hosts observed at 
redshift $z_{\rm obs}$ for different Type~Ia SN delay-time distributions. 
For a given $z_{\rm obs}$, longer minimum delay times and shallower slopes require higher $z_{\rm form}$
for Type~Ia SNe to produce sufficient iron (and nickel) by the observed epoch. 
Conversely, for a given delay-time distributions, the separation $\Delta z=z_{\rm form}-z_{\rm obs}$ increases 
with $z_{\rm obs}$, reflecting the limited cosmic time available for iron enrichment at higher redshift.
As notable examples, CAPERS-LRD-z9 ($z=9.288$; \cite{Taylor_2025b}) and CW-LRD-z10 ($z=10.36$; \cite{Tanaka_2025}) 
show tentative iron emission in their low-resolution PRISM spectra.
If their iron enrichment is attributed to Type~Ia SNe, their formation redshifts would be as high as $z_{\rm form}\gtrsim 15$,
even for the most conservative delay-time distribution models considered here.

At present, only \sourcenumber\ individual LRDs have reported detections of both [Ni~{\sc ii}]$\lambda 7379$ 
and [Fe~{\sc ii}]$\lambda 7155$, both at $z<4$, while measurements at higher redshifts rely on stacked spectrum. 
Future observations targeting individual [Ni~{\sc ii}] and [Fe~{\sc ii}] emission lines in some LRDs that contribute to
the stack spectrum would be a promising step toward extending abundance measurements to higher redshifts.
With substantially larger samples, measurements of [Ni/Fe] and [Fe/Mg] across the redshift range accessible 
to JWST/NIRSpec could constrain both the minimum delay time and the delay-time distribution of Type~Ia SNe at the high redshifts. 
The redshift evolution of these abundance ratios would therefore probe not only the onset of Type~Ia enrichment 
but also the subsequent buildup of iron-group elements in LRD host galaxies.

\section{Conclusion}

We investigate the origin of iron enrichment in LRDs through JWST/NIRSpec spectral analyses.
The high [Ni/Fe] and [Fe/Mg] abundance ratios favor Type~Ia SNe, whose thermonuclear explosions produce 
substantial amounts of iron and stable nickel. 
In contrast, the other types of explosions (CCSNe, HNe, or PISNe), which hardly produce both the high abundance ratios
simultaneously, are disfavored. 
Importantly, similar abundance patterns are found not only in individual LRDs with high S/N spectra but also 
in a stack of an independent sample of LRDs at higher redshifts and a local LRD analog. 
This agreement suggests that the enrichment pattern is a characteristic of the LRD population 
rather than a unique feature of individual sources.

If Type~Ia SNe are responsible for the iron enrichment in LRDs, the delay-time distribution of 
these explosions becomes a key probe of their formation history. 
Assuming a canonical power-law form of the delay-time distribution, we find that a minimum delay time 
of $\tau_{\rm min}\sim40$--$100$~Myr is required, favoring a population of prompt Type~Ia SNe with short delays 
following the onset of star formation. 
At the same time, explosions at longer delays make an important contribution to the cumulative iron enrichment. 
The detection of iron-enriched LRDs at increasingly high redshifts can therefore constrain their formation epochs, 
providing a chemical clock that indirectly probes when star formation first began in their host galaxies.

Prompt Type~Ia SNe are expected to originate from single-degenerate channels, in which a WD accretes matter 
from a non-degenerate companion, such as a main-sequence star, red-giant or asymptotic-giant-branch (AGB) star, 
or helium star \cite{Hachisu_1999,Yoon_Langer_2003,B.Wang_2009,Meng_Podsiadlowski_2017}. 
These channels can produce short delay times because only one star needs to evolve into a WD, 
but the WD progenitor should lie in a mass range that avoids electron-capture or CCSNe.
Intriguingly, stars near the upper mass limit for WD formation ($M_{\rm ZAMS}\lesssim 8~\msun$ \cite{Matteucci_Recchi_2001}) may also leave 
distinctive chemical signatures through AGB nucleosynthesis, as suggested by abundance anomalies 
observed in globular clusters \cite{Bastian_Lardo_2018}. 
Extending chemical diagnostics beyond iron, nickel, and magnesium could thus provide independent 
constraints on the progenitor population and the assembly history of LRD host galaxies 
\cite{Kokorev_Al_2026,Torralba_N_2026}, where the seeds of early massive black holes emerge.

\backmatter

\bmhead{Acknowledgements}
We greatly thank Makoto Ando, Keiichi Maeda, Ashwani Pandey, Dong Subo, Ataru Tanikawa, and Jialai Wang for constructive discussions.
K.I. acknowledges support from the National Natural Science Foundation of China (12573015, W2532003), 
the Beijing Natural Science Foundation (IS25003), and the China Manned Space Program (CMS-CSST-2025-A09). 
This work is supported by the High-performance Computing Platform of Peking University.
T.T. is supported by Japan Society for the Promotion of Science (JSPS) KAKENHI Grant Number JP25KJ0750 and the Forefront Physics and Mathematics Program to Drive Transformation (FoPM), a World-leading Innovative Graduate Study (WINGS) Program at the University of Tokyo.
Kavli IPMU is supported by World Premier International Research Center Initiative (WPI), MEXT, Japan.
M.O. is supported by JSPS KAKENHI Grant Number 26K07155. 
This work is based on observations made with the
NASA/ESA/CSA James Webb Space Telescope. The data were obtained from the
Mikulski Archive for Space Telescopes (MAST) at the Space Telescope Science Institute.

\section*{Declarations}

\begin{itemize}

\item Competing interests: The authors declare no competing interests.

\item Ethics approval and consent to participate: Not applicable.

\item Consent for publication: Not applicable.

\item Data availability: The data supporting the findings of this study are available from the corresponding author upon reasonable request. 

\item Materials availability: Not applicable.

\item Code availability: The Fortran codes used in this work are also available from the corresponding author upon reasonable request. 

\item Author contribution: K.I. led the project, performed the theoretical calculations, modeled the chemical evolution of LRD host galaxies, and wrote the main body of the manuscript.
T.T. performed the spectral analysis and wrote the corresponding sections of the manuscript.
 All authors contributed to the interpretation of the results, discussion, and preparation of the manuscript.

\item Use of generative AI: ChatGPT-5.6 Luna was used to assist with language editing and improving the clarity of the manuscript. 
The authors reviewed and validated all AI-assisted content and take full responsibility for all scientific and technical contents of the manuscript.

\end{itemize}

\bibliography{sn-bibliography}


\section*{Methods}

\subsection*{Supernova yield models}
\label{sec:sn_yield}

\begin{figure*}[ht]
\centering
\includegraphics[width=0.9\textwidth]{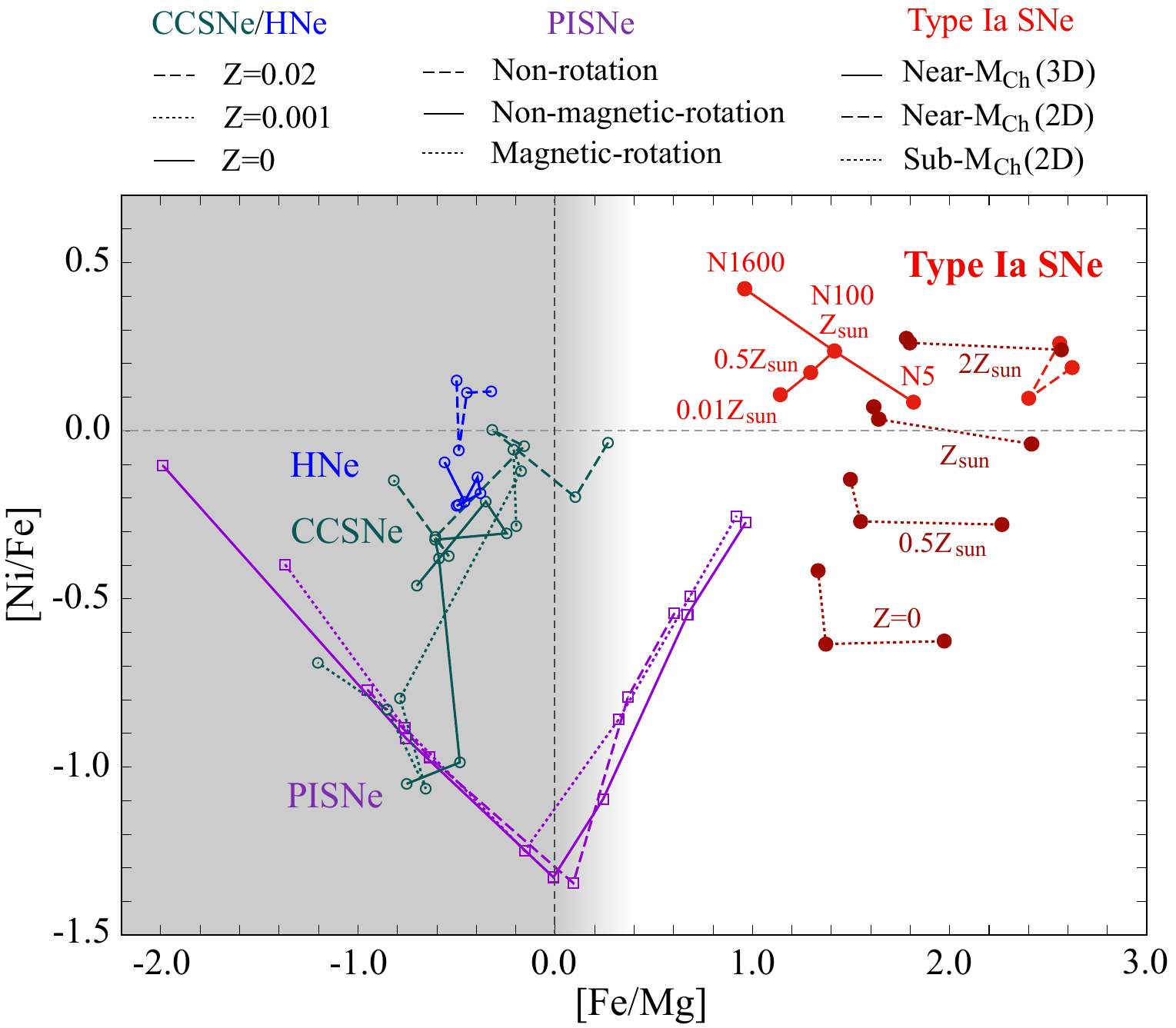}
\vspace{2mm}
\caption{Abundance ratios of [Fe/Mg] and [Ni/Fe] in nucleosynthetic yields of {\it single} Type~Ia SNe \cite{Seitenzahl_2013,Leung_Nomoto_2018,Leung_Nomoto_2020}, PISNe \cite{Takahashi_2018}, CCSNe, and HNe \cite{Nomoto_2013}. 
Both Type~Ia SNe and massive PISNe can produce the high ratios of ${\rm [Fe/Mg]}\gtrsim 0$ inferred from 
the Fe~{\sc ii}/Mg~{\sc ii} flux ratios observed in LRDs \cite{Ando_2026}.
Among the two channels, Type~Ia-dominated enrichment can produce supersolar [Ni/Fe] ratios, except when the SN~Ia population is dominated by sub-$M_{\rm Ch}$ explosions of metal-poor progenitors.
}
\label{fig:FeMgNi}
\end{figure*}

In this paper, we consider the element abundance patterns expected from different SN channels, including CCSNe, HNe, PISNe, and Type~Ia SNe. 
Figure~\ref{fig:FeMgNi} summarizes the abundance ratios calculated from the nucleosynthetic yield models for {\it single} explosion models as
\begin{equation}
{\rm [X/Y]} =
\log_{10}\left(\frac{M_{\rm X}/A_{\rm X}}
{M_{\rm Y}/A_{\rm Y}}\right)
-
\log_{10}\left(\frac{N_{\rm X}}{N_{\rm Y}}\right)_\odot ,
\end{equation}
where $M_{\rm X}$ and $A_{\rm X}$ are the ejecta mass and atomic mass of element X, respectively, and the solar abundance pattern is adopted from \citet{Asplund_2021}.

For CCSNe and HNe, we adopt the stellar progenitor models from \citet{Nomoto_2013}. 
CCSNe originate from the gravitational collapse of massive stars and synthesize iron-group elements through explosive silicon burning, 
while simultaneously ejecting large amounts of $\alpha$-elements produced during the earlier burning stages. 
In Figure~\ref{fig:FeMgNi}, we compile CCSN models with metallicities of $Z=0.02$ (dashed), $0.001$ (dotted), and $0$ (solid) over 
a wide range of ZAMS masses ($13\leq M_{\rm ZAMS}/\msun\leq40$). 
The $Z=0$ models do not provide the $40~\msun$ progenitor.
For all CCSN models, the explosion energy is fixed to $E_{\rm SN}=10^{51}~{\rm erg}$.
For HN models, we consider different progenitor mass ranges depending on metallicity; $20\leq M_{\rm ZAMS}/\msun\leq 40$ for $Z=0.02$ 
and $20\leq M_{\rm ZAMS}/\msun\leq 140$ for $Z=0$.
The explosion energies increase with progenitor mass and reach $E_{\rm SN}\simeq 10^{52-53}~{\rm erg}$ for the most massive progenitors.

Both CCSNe and HNe produce substantial amounts of $\alpha$-elements together with iron-group elements, resulting in moderate [Fe/Mg] ratios.
The production of stable nickel in CCSNe is generally limited because the neutron excess in the explosive burning region is relatively small. 
In contrast, energetic HN explosions can increase the mass of material undergoing complete silicon burning and $\alpha$-rich freeze-out, thereby enhancing the production of neutron-rich iron-group nuclei.
For instance, the metal-rich HN models ($Z=0.02$) reach ${\rm [Ni/Fe]}\gtrsim 0$ while keeping ${\rm [Fe/Mg]}\lesssim -0.4$.
Nevertheless, the predicted Ni-enhancement remains weaker than that in Type~Ia SNe.

For PISNe, we adopt the Population III ($Z=0$) stellar explosion models of \citet{Takahashi_2018}. 
PISNe occur in very massive stars with helium core masses in the pair-instability regime and completely 
disrupt the progenitor through explosive oxygen and silicon burning. 
These explosions can synthesize large amounts of $^{56}$Ni, which subsequently decays into $^{56}$Fe, and 
therefore can enrich galaxies with substantial amounts of iron \cite{Heger_Woosley_2002,Wise_Abel_2008}. 
However, because the explosion proceeds at relatively low densities, neutronization through electron capture is inefficient, leading to very small production of stable neutron-rich isotopes such as $^{58}$Ni and $^{60}$Ni. 
Therefore, PISNe result in a distinct region with low ratios of $-1.5\lesssim {\rm [Ni/Fe]}\lesssim 0$.
The [Fe/Mg] value increases with the progenitor mass.
The solar abundance ratio is reproduced by massive PISNe with $M_{\rm ZAMS}\gtrsim 200~\msun$.
We show three sets of PISN models with different properties of stellar rotation and magnetic field effects: non-magnetic rotating models (solid), non-rotating models (dashed), and magnetic rotating models (dotted).
The stellar mass of PISN progenitors ranges over $180~\msun \leq M_{\rm ZAMS} \leq 280~\msun$
for the non-rotating case and $160~\msun \leq M_{\rm ZAMS} \leq 260~\msun$ for the two other cases.
The differences among these models have only minor effects on the predicted [Fe/Mg] and [Ni/Fe] ratios.

For Type~Ia SNe, we consider both near-Chandrasekhar-mass (near-$M_{\rm Ch}$) and 
sub-Chandrasekhar-mass (sub-$M_{\rm Ch}$) explosion models.
The near-$M_{\rm Ch}$ models are taken from the three-dimensional 
simulations of \citet{Seitenzahl_2013} (solid). 
In these models, the high central density of the WD enables substantial electron capture during nuclear burning, producing neutron-rich iron-group nuclei including stable nickel isotopes such as $^{58}$Ni and $^{60}$Ni.
While the resulting abundance patterns depend on the ignition geometry and the strength of the initial deflagration phase, the near-$M_{\rm Ch}$ models generally predict enhanced [Ni/Fe] ratios compared with other explosion channels.
We show three representative models (N5, N100, and N1600), where larger $N_k$ corresponds to a larger number of ignition kernels.
The models with larger $N_k$ generally predict higher [Ni/Fe] and lower [Fe/Mg] ratios.
Two-dimensional near-$M_{\rm Ch}$ simulations by \citet{Leung_Nomoto_2018} show similar [Ni/Fe] ratios, 
although their [Fe/Mg] ratios are enhanced by up to an order of magnitude.

For comparison, we also include sub-$M_{\rm Ch}$ double-detonation models from \citet{Leung_Nomoto_2020}. 
In these explosions, the lower central density of the WD suppresses electron capture, generally resulting in 
lower production of stable nickel than in near-$M_{\rm Ch}$ models. 
The predicted abundance patterns depend on the WD mass and helium-shell properties.
Here, we show three benchmark models (110-100-2-50, 100-050-2-S50, and 110-050-2-B50; see their Tables~6, 8, and 10), which explore different WD and helium-shell configurations.

The production of stable nickel in Type~Ia SNe remains subject to uncertainties associated with the progenitor properties, 
explosion mechanism, and nuclear reaction rates (e.g., \citep{Blondin_2022} and references therein).
Among them, progenitor metallicity is particularly relevant to chemical enrichment in the early universe.
In sub-$M_{\rm Ch}$ explosions, the neutron excess required for stable nickel production largely originates from 
$^{22}$Ne inherited from the nuclear processing of CNO elements in the progenitor star.
As a result, sub-$M_{\rm Ch}$ models exhibit a strong positive metallicity dependence, 
yielding ${\rm [Ni/Fe]}\gtrsim 0$ at $Z\gtrsim \zsun$ but a minimum value of 
${\rm [Ni/Fe]}\simeq-0.6$ at a limit of $Z=0$ \citep{Leung_Nomoto_2020}.
In contrast, near-$M_{\rm Ch}$ explosions generate neutron-rich nuclei through electron capture during high-density burning,
making their [Ni/Fe] ratios less sensitive to the initial metallicity.
The representative near-$M_{\rm Ch}$ models retain supersolar ratios of ${\rm [Ni/Fe]}\gtrsim 0.1$ even at 
$Z\simeq 0.01~\zsun$ \citep{Seitenzahl_2013,Leung_Nomoto_2018}.
Although subsolar progenitor metallicities may be expected at high redshifts, rapid chemical enrichment in 
the compact nuclear regions of LRDs could allow the formation of metal-rich SN~Ia progenitors.
The metallicity dependence of the nucleosynthetic yields should therefore be taken into account when interpreting the observed abundance ratios.

Although the absolute yields vary among explosion models and progenitor properties, the relative trends are robust: 
Type~Ia SNe, particularly near $M_{\rm Ch}$ explosion models, produce enhanced stable nickel relative to iron,
whereas CCSNe, HNe, and PISNe generally predict lower [Ni/Fe] ratios. 
This difference provides a sensitive diagnostic of the origin of iron-group enrichment in LRDs.

\subsection*{Chemical evolution}
\label{sec:chem_evol}

All types of SN explosions originate from stellar activity.
Here, we calculate the time evolution of the metal yields from each explosion channel, using the nucleosynthetic yield models described in the previous section of Methods.
The cumulative mass of element X produced by explosion channel $k~(={\rm CCSN,~HN,~PISN,~Type~Ia~SN})$ by a time $t$ since the onset of the star formation is given by
\begin{equation}
    M_{\rm X}^k(t)= \int_0^t R_{\rm SN}^k(t') Y_{\rm X}^k {\rm d}t' = \int_0^t \int_0^{t'}\psi(t'-\tau)\Phi_k(\tau) Y_{\rm X}^k ~{\rm d}\tau {\rm d}t',
\end{equation}
where $R_{\rm SN}^k$ is the SN rate, $Y_{\rm X}^k$ is the stellar-yield-weighted mass of element X produced 
per explosion of type $k$, 
$\psi(t)$ is the star formation rate at time $t$, and $\Phi_k(\tau)$ is the delay-time kernel for each explosion channel.
The star formation history is characterized by an exponential function as $\psi(t) = \psi_0\exp(-t/t_\star)$,
where $\psi_0$ gives the normalization of the star formation rate and $t_\star=100~{\rm Myr}$ is adopted.
While the absolute values of stellar mass and supernova yield mass are determined by $\psi_0$,
the abundance ratios of yields are kept independent of the choice of $\psi_0$.

For supernovae originating from massive stars (CCSNe, HNe, and PISNe), the delay-time kernel is determined 
by the lifetimes of massive stars,
\begin{equation}
    \Phi_{\rm CCSN}(\tau)=\int_{M_{\rm SN,min}}^{M_{\rm max}} \phi(M)\delta(\tau-\tau_M){\rm d}M,
\end{equation}
where $\phi(M)$ is the stellar IMF, $\tau_M$ is the lifetime of a star with mass of $M$, and 
$M_{\rm SN,min}=13~\msun$ is the minimum stellar mass that explodes as a CCSN.
We adopt a single power-law stellar IMF over a mass range of $M_{\rm min}(=0.1~\msun)\leq M\leq M_{\rm max}(=300~\msun)$ 
with a slope of $\gamma$, and consider two cases of $\gamma=-2.35$ (Salpeter IMF) and $\gamma=-1.35$ (top-heavy IMF).
The PISN contribution is treated analogously, but the integration is restricted to the stellar-mass range 
that undergoes pair instability.

For Type Ia SNe, we adopt a power-law delay-time distribution,
\begin{equation}
    \Phi_{\rm Ia}(\tau)=\frac{A_{\rm Ia}(\eta-1)\tau_{\rm max}^\eta}{\tau_{\rm min}\tau_{\rm max}^\eta - \tau_{\rm max}\tau_{\rm min}^\eta}\left(\frac{\tau}{\tau_{\rm min}}\right)^{-\eta},
\end{equation}
where $\eta$ is the power-law index of the delay-time distribution ($\eta \neq 1$), and $\tau_{\rm min}$ and $\tau_{\rm max}$ are the minimum 
and maximum delay time of Type~Ia SNe since star formation.
In this study, we adopt $\tau_{\rm min}=40~{\rm Myr}$ as our fiducial choice but is treated as a free parameter ranging $40~{\rm Myr}\leq \tau_{\rm min}\leq 1~{\rm Gyr}$.
$\tau_{\rm max}$ is set to $13.8~{\rm Gyr}$.
The power-law index and normalization of the delay-time distribution of Type~Ia SNe are observationally found to depend on the type of their host galaxies.
Motivated by cumulative observational constraints, we adopt $A_{\rm Ia}=2\times10^{-3}~M_\odot^{-1}$ for $\eta=1.1$ (our fiducial model) and 
$A_{\rm Ia}=5\times10^{-3}~M_\odot^{-1}$ for $\eta=1.4$ (rapid decay model) \cite{Maoz_Graur_2017}.

\begin{figure*}[ht]
\centering
\includegraphics[width=0.9\textwidth]{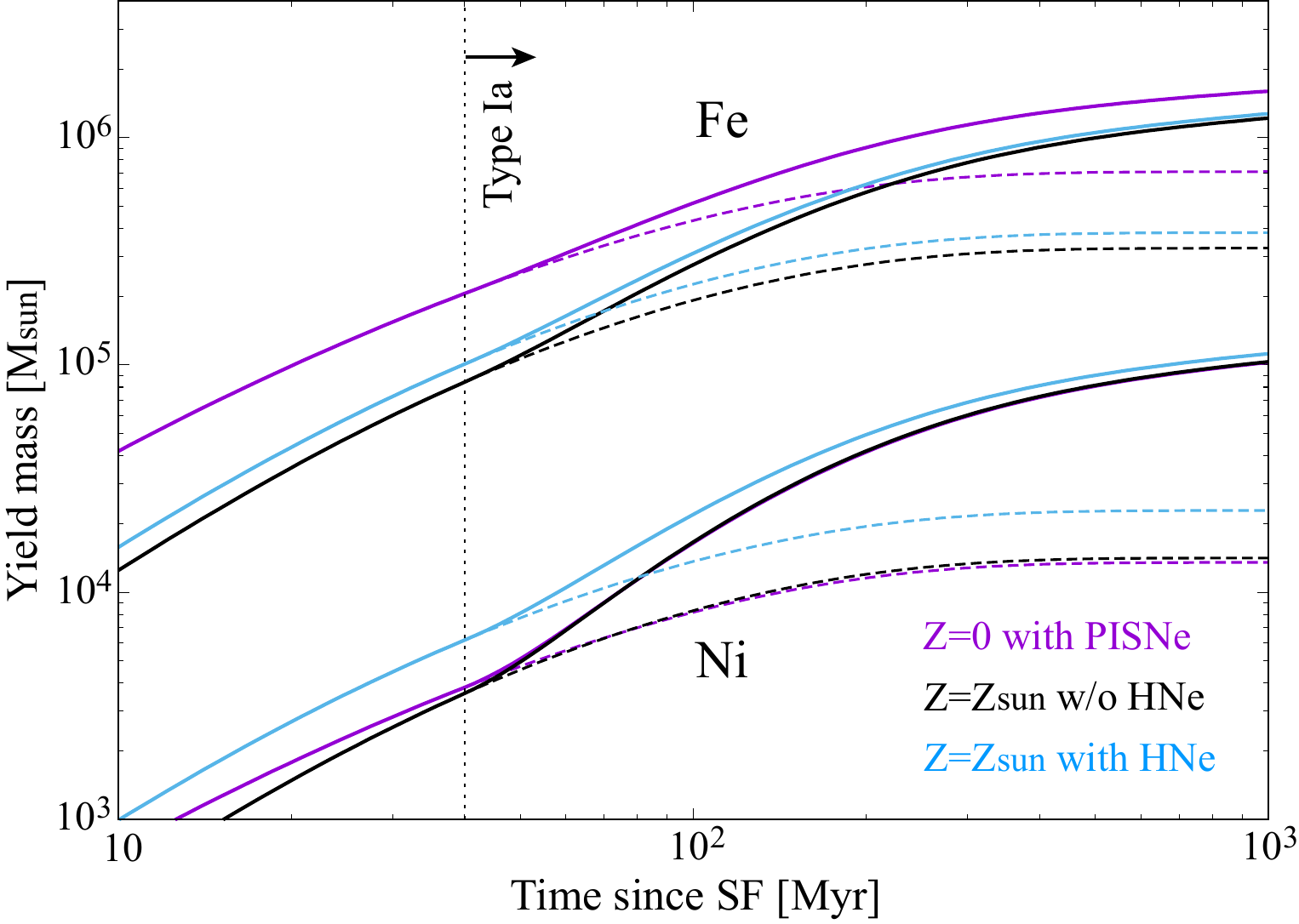}
\vspace{2mm}
\caption{Time evolution of the cumulative iron and stable nickel masses for different supernova enrichment models.
Black curves show the fiducial model including CCSNe and Type~Ia SNe for a solar-metallicity stellar population.
Cyan curves additionally include HN yields, and magenta curves show a metal-free stellar population including PISN contributions.
Type~Ia SNe are assumed to contribute following the delay-time distribution with $\eta=1.1$ and $\tau_{\rm min}=40~{\rm Myr}$.
At late times, iron and stable nickel production is dominated by Type~Ia SNe; dashed curves show the corresponding models excluding Type~Ia yields.
}\label{fig:Mass_FeNi}
\end{figure*}

Figure~\ref{fig:Mass_FeNi} presents the time evolution of the cumulative masses of iron and stable nickel 
synthesized by different supernova channels.
The star formation rate is normalized to $\psi_0=10~\msunyr$, yielding a total stellar mass of $M_\star=10^9~\msun$. 
The fiducial model assumes a solar-metallicity stellar population that gives rise to CCSNe and Type~Ia SNe, 
while excluding HNe and PISNe.
CCSNe produce both iron and nickel in the early phase and their cumulative yields saturate after 
the star formation timescale $t_{\star}=100~{\rm Myr}$.
In contrast, Type~Ia SNe begin contributing after the minimum delay time and continue to enrich the system
according to the adopted delay-time distribution with $\eta=1.1$ and $\tau_{\rm min}=40~{\rm Myr}$.
Their cumulative iron and nickel yields increase at later times. 
In the fiducial model, Type~Ia SNe become the dominant source of both elements at $t\gtrsim200~{\rm Myr}$, 
by which time approximately 30\% of the total number of Type~Ia SNe expected from the cumulative stellar mass 
of $M_\star=10^9~\msun$ have exploded.
This fraction is adopted as a reference threshold for sufficient iron enrichment by Type~Ia SNe in Figure~\ref{fig:z_obs_form}.

Including HN yields leaves the total iron production nearly unchanged but enhances the non-Type~Ia contribution 
to stable nickel by a factor of $\approx 1.6$.
Nevertheless, Type~Ia SNe dominate the production of both elements at late times.
For a metal-free stellar population, PISNe produce substantial iron, approximately twice that from CCSNe 
and $\sim 40\%$ of the total iron budget, but contribute negligibly to stable nickel.

The evolutionary tracks of the [Fe/Mg] and [Ni/Fe] abundance ratios for the three cases are shown in 
Figure~\ref{fig:FeMgNi_evo}.

\subsection*{Data and Sample}

In the JWST/NIRSpec PRISM spectra ($R\sim100$), [Fe~{\sc ii}]$\lambda7155$ cannot be reliably separated from nearby lines, 
such as [Ar~{\sc iii}]$\lambda7136$, [Fe~{\sc ii}]$\lambda7172$, and strong He~{\sc i}~$\lambda7065$ with a broad component.
Similarly, [Ni~{\sc ii}]$\lambda7379$ cannot be reliably distinguished from the [O~{\sc ii}]+[Ca~{\sc ii}] complex at 
$\lambda_{\rm rest}\simeq 7320$--$7330~{\rm \AA}$ and [Ni~{\sc ii}]$\lambda7412$.
We therefore focus on medium-resolution JWST/NIRSpec grating spectra ($R\sim1,000$), which provide sufficient spectral resolution 
to distinguish these features while allowing us to characterize the underlying continuum.
High-resolution grating spectra can also be used, when the integration time is sufficient to achieve adequate sensitivity 
to the emission lines of interest.

For the individual-object analysis, we searched publicly available JWST/NIRSpec medium- and high-resolution grating spectra of LRDs 
reported in the literature and selected promising candidates for detailed spectral analysis based on visual inspection. 
This selection was intended to identify objects suitable for line identification and abundance analysis, rather than 
to construct a statistically complete or representative sample.
We identified two bright LRDs with secure detections of both [Fe~{\sc ii}]$\lambda7155$ and [Ni~{\sc ii}]$\lambda7379$.

\vspace{3mm}
\noindent \textbf{\GN:}
An LRD at $z=2.26$ (``Rosetta Stone''\cite{Juodzbalis_2024}) found in the GOODS-North field covered by the JADES survey \citep{Eisenstein_2023}.
Both [Fe~{\sc ii}]$\lambda7155$ and [Ni~{\sc ii}]$\lambda7379$ are covered by the NIRSpec/G235M spectrum with exposure time of 1.7 hours in GTO\#1181 (PI D.~Eisenstein).

\vspace{3mm}
\noindent \textbf{\GLIMPSE:}
A strongly lensed LRD at $z=3.501$ in the Abell S1063 field covered by the GLIMPSE survey (PID: 3293; PIs H.~Atek \& J.~Chisholm; \citep{Atek2025_GLIMPSE}), with $M_{\rm UV}=-17.27\pm0.05$ after magnification correction with $\mu=2.04\pm0.21$ \citep{Kokorev_2026a}.
We use the combined NIRSpec/G395M spectrum from two MSA observations with the total exposure time of 20.55 hours in GLIMPSE DDT (DDT\#9223, PIs S.~Fujimoto and R.~Naidu), processed and published by \citet{Kokorev_2026a}\footnote{\url{https://zenodo.org/records/17575391}}.

\vspace{3mm}
\noindent \textbf{G395M stack:}
Compared to the bright LRDs at lower redshifts described above, we do not identify any individual LRDs at higher redshifts in our sample 
with secure detections of both [Fe~{\sc ii}]$\lambda7155$ and [Ni~{\sc ii}]$\lambda7379$.
Therefore, we construct a stacked spectrum to search for [Ni~{\sc ii}]$\lambda7379$ emission that is too weak to be reliably identified in individual sources.

We compile medium-resolution JWST/NIRSpec spectra of 70 LRDs at $4<z<6$ from the RUBIES (GO\#4233, PIs: A.~de~Graaff \& G.~Brammer) and the EMBER (GO\#7076, PI: H.~B.~Akins) surveys.
For EMBER, we use observations obtained before February 2026, while the RUBIES sample consists of LRDs identified by \citet{deGraaff_2025c}.
The sample has a median redshift of $z_{\rm med}=5.27$ and a mean redshift of $z_{\rm mean}=5.18$.
We then construct an inverse-variance-weighted mean stack spectrum of the G395M spectra of those LRDs.
Details of the LRD selection, data processing, and the stacking analysis will be presented in Akins et al.~(in preparation).
Note that {\GN} and {\GLIMPSE} discussed above are not included in the stack.

\vspace{3mm}
\noindent \textbf{\Egg:}
In addition to the JWST-observed LRDs described above, we also examine a local LRD analogue, \Egg\ at $z=0.1007$ (``The Egg'' \cite{Lin_2026}).
Both [Fe~{\sc ii}]$\lambda7155$ and [Ni~{\sc ii}]$\lambda7379$ are covered by the red channel of the LBT/MODS spectrum, and we use the spectrum processed and published by \citet{Lin_2026} using \texttt{Pypeit} library \cite{Pypeit}.
\Egg\ is at a much lower redshift than the JWST-observed LRDs above and does not provide strong constraints on the chemical enrichment on its host galaxy.
However, due to the spectral resolution of LBT/MODS ($R\sim 2,\!300$) higher than the JWST/NIRSpec medium-resolution grating spectra and a higher S/N, the spectrum enables robust detection of lines that are tentatively detected in the JWST/NIRSpec spectra.
Therefore, we apply the same spectral fitting procedure as that adopted for the JWST/NIRSpec spectra and use the results as an additional test of the robustness of our analysis.

\vspace{3mm}

\subsection*{Spectral line fitting}

We perform spectral fitting over the rest-frame wavelength range $\lambda_{\rm rest}=6800$--$7600~{\rm \AA}$.
Our model includes multiple narrow emission lines of He~{\sc i}~$\lambda 7065$, [Ar~{\sc iii}]$\lambda 7136$, [Fe~{\sc ii}]$\lambda 7155$, [Fe~{\sc ii}]$\lambda 7172$, 
He~{\sc i}~$\lambda 7281$, [Ca~{\sc ii}]$\lambda 7291$, [Ni~{\sc ii}]$\lambda 7379$, [Fe~{\sc ii}]$\lambda 7388$, [Ni~{\sc ii}]$\lambda 7412$, and [Fe~{\sc ii}]$\lambda 7453$ together with a power-law continuum ($F_\lambda \propto \lambda ^{\beta}$).
Each emission line is modeled with a single Gaussian function characterized by its integrated line flux, intrinsic full width at half maximum (FWHM), and velocity shift $\Delta v$.
We assume that narrow lines share a common intrinsic FWHM and velocity shift restricted to $10~\kms\leq {\rm FWHM}\leq 500~\kms$ and $|\Delta v|\leq 150~\kms$, respectively.
[O~{\sc ii}]$\lambda\lambda 7319,7320$, [Ca~{\sc ii}]$\lambda 7324$, and [O~{\sc ii}]$\lambda\lambda 7330,7331$ are blended at the spectral resolution of the data and is modeled as a single Gaussian component representing the [O~{\sc ii}]+[Ca~{\sc ii}] complex, with an FWHM of $\sim700$--$1,000~\kms$.
The He~{\sc i} lines and the [O~{\sc ii}]+[Ca~{\sc ii}] complex have independent velocity shifts restricted to $|\Delta v|\leq 500~\kms$.
For the He~{\sc i} lines, in addition to a narrow component, we add a broad component with FWHM of $1,000$--$10,000~\kms$ with an independent velocity shift of its narrow line.
Therefore, we model this complex as a single Gaussian component with a free FWHM of $300$--$2,500~\kms$.

For \GN\ and \GLIMPSE, we account for instrumental broadening using the wavelength-dependent point-source spectral resolutions of NIRSpec/G235M and G395M, respectively, obtained with \texttt{unite} \citep{hviding_unite}, which is based on \citep{deGraaff2024_MSA}.
For the G395M stacked spectrum, which combines spectra obtained at different observed wavelengths,and \Egg, we do not explicitly account for the LSF broadening.

In the fitting, we compare the Bayesian information criterion (BIC) of models with and without each narrow line and include it in the final model only when its inclusion improves the BIC by $\Delta{\rm BIC}>0$, where $\Delta{\rm BIC}$ is defined as BIC without minus BIC with each line.
We fit the model using Markov chain Monte Carlo (MCMC) sampling with \texttt{emcee} \citep{emcee} and estimate the uncertainties of the fitting parameters using the sampled chains.

Table~\ref{tab:line_fitting_shared} summarizes the line fitting parameters for the three sources, and the fitted model spectra 
are shown in Figure~\ref{fig:spectra_shared} (black solid and gray dashed curves).
[Fe~{\sc ii}]$\lambda7155$ and [Ni~{\sc ii}]$\lambda7379$, both key lines used to estimate the [Ni/Fe] abundance ratio, 
are detected with signal-to-noise ratios of $\gtrsim5$.
Their detections are also supported from BIC differences of $\Delta{\rm BIC}>+24.2$, strongly disfavoring the models without [Fe~{\sc ii}]$\lambda7155$ and [Ni~{\sc ii}]$\lambda7379$ lines.
The estimated [Ni~{\sc ii}]$\lambda7379$/[Fe~{\sc ii}]$\lambda7155$ flux ratios are $r=0.55^{+0.13}_{-0.12}$, $0.74^{+0.11}_{-0.10}$, $0.62^{+0.13}_{-0.11}$, and $0.56^{+0.03}_{-0.03}$ for \GN, \GLIMPSE, G395M stack, and \Egg, respectively.
Using Equation~(\ref{eq:FeNi_convert}), these flux ratios result in the abundance ratios of [Ni/Fe]$=0.117^{+0.090}_{-0.104}$, $0.249^{+0.059}_{-0.063}$, $0.169^{+0.081}_{-0.086}$, and $0.128^{+0.026}_{-0.028}$ for \GN, \GLIMPSE, G395M stack, and \Egg, respectively.

\subsection*{Consistency of [Fe~{\sc ii}] line ratios with theoretical values}

Among the [Fe~{\sc ii}] emission lines, [Fe~{\sc ii}]$\lambda7155$ and [Fe~{\sc ii}]$\lambda7453$ share the common upper energy level ($a\,^2G_{9/2}$), while [Fe~{\sc ii}]$\lambda7172$ and [Fe~{\sc ii}]$\lambda7388$ share another common upper level ($a\,^2G_{7/2}$).
Therefore, for each pair, the line flux ratio is determined by the Einstein $A$-coefficients and photon energy, independent of the electron temperature and density, as long as the emission is the optically thin limit.
Using the transition probabilities adopted by \citet{Jerkstrand_2015}, the theoretically predicted ratios of line intensities are given by
\begin{equation}
\frac{I(\lambda7388)}{I(\lambda7172)} = \frac{A_{7388} \nu_{7388}}{A_{7172} \nu_{7172}} \simeq 0.74, \label{eq:7388_7122}
\end{equation}
and
\begin{equation}
\frac{I(\lambda7453)}{I(\lambda7155)} = \frac{A_{7453}\nu_{7453}}{A_{7155}\nu_{7155}} \simeq 0.31.  \label{eq:7453_7155}
\end{equation}

Based on the fitted flux or $3\sigma$ upper limits estimated from a mock analysis assuming the same FWHM and flux uncertainty, we derive the flux ratios or their upper limits.
As summarized in Table~\ref{tab:line_fitting_shared}, the measured line ratios are broadly consistent with the theoretical predictions within the uncertainties of $\pm 2\sigma$, or their upper limits are above the predicted values.
These results are consistent with the optically thin assumption adopted in our analysis.

Note that [Fe~{\sc ii}]$\lambda7388$ lies close to [Ni~{\sc ii}]$\lambda7379$ with the rest-frame wavelength separation of $\Delta\lambda_{\rm rest}=10.33~\text{\AA}$.
The point-source spectral resolution for \GN\ and \GLIMPSE\ at the observed wavelength of [Ni\,{\sc ii}]$\lambda7378$ are $R\simeq 1,\!800$ and $1,\!500$  \cite{hviding_unite}, equivalent to instrumental FWHMs of $\Delta\lambda\simeq 4.0$ and $4.9~\text{\AA}$, respectively.
Therefore, [Fe~{\sc ii}]$\lambda7388$ and [Ni~{\sc ii}]$\lambda7379$ can be spectroscopically distinguished, although partial blending cannot be completely excluded.

\begin{figure}[ht]
\centering
\includegraphics[width=0.99\textwidth]{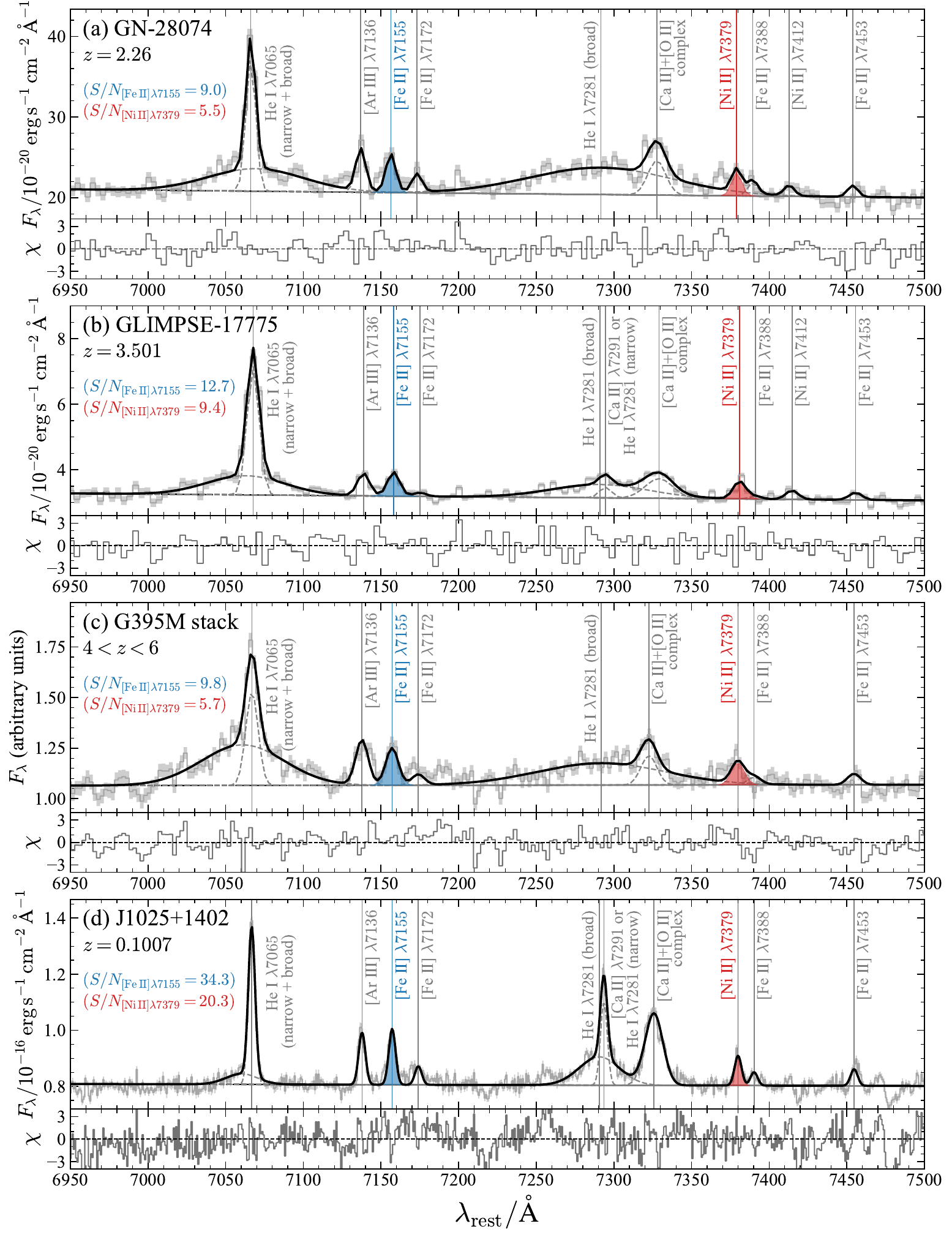}
\caption{
Same as Figure\,\ref{fig:spectra_shared}, but with fixing the flux ratios of the two [Fe~{\sc ii}] line pairs to their theoretical values derived in Equations~(\ref{eq:7388_7122}) and (\ref{eq:7453_7155}).
}
\label{fig:spectra_theory}
\end{figure}

To further assess the possible contamination of [Ni~{\sc ii}]$\lambda7379$ by [Fe~{\sc ii}]$\lambda7388$, we repeat the spectral fitting while fixing the flux ratios of the two [Fe~{\sc ii}] line pairs to their theoretical values derived in Equations~(\ref{eq:7388_7122}) and (\ref{eq:7453_7155}).
The fitting results shown in Table~\ref{tab:line_fitting_theory} and Figure~\ref{fig:spectra_theory} remain broadly consistent with those of our fiducial models (Table\,\ref{tab:line_fitting_shared} and Figure\,\ref{fig:spectra_shared}), and the inferred [Ni/Fe] abundance ratios of $\simeq 0.1$--$0.2$ do not change significantly.
Therefore, we conclude that our main results and discussions are not significantly affected by possible contamination from [Fe~{\sc ii}]$\lambda7388$.

\subsection*{Validity of the [Ni/Fe] abundance conversion}

\subsubsection*{(i) Collisional non-LTE effects}

The conversion of the [Fe~{\sc ii}]$\lambda 7155$/[Ni~{\sc ii}]$\lambda 7379$ line flux ratio to 
the [Ni/Fe] abundance ratio is applicable when the populations of the energy levels associated 
with these transitions are close to their local thermodynamic equilibrium (LTE) values. 
This assumption is justified by calculations of non-LTE excitation and ionization in SN ejecta, 
which account for the relevant physical processes and demonstrate that the populations of 
these levels approach their LTE values under the given conditions.

We further examine whether the conversion relation remains valid at densities below the critical densities of the two transitions.
The critical densities of [Fe~{\sc ii}]$\lambda 7155$ and [Ni~{\sc ii}]$\lambda 7379$ are both approximately $10^7~{\rm cm^{-3}}$ and differ by only $\sim 2\%$ over $5000\leq T_{\rm e}/{\rm K}\leq 10,000$, implying that the density dependence largely cancels in the flux ratio.
To test this expectation, we perform CLOUDY simulations for a plane-parallel gas slab over $10^5\leq n_{\rm e}/{\rm cm^{-3}}\leq 10^{11}$ without an externally incident radiation field, thereby isolating the effects of collisional excitation and de-excitation.
The resulting [Ni~{\sc ii}]$\lambda 7379$/[Fe~{\sc ii}]$\lambda 7155$
ratio deviates from its LTE value by only $\simeq 1.3\%$ across this density range.
This result demonstrates that the conversion relation is insensitive to non-LTE effects and applicable over a broad range of electron densities.

\subsection*{(ii) Fluorescence Excitation of [Ni~{\sc ii}]}

An additional excitation mechanism, continuum fluorescence, may affect the
[Ni~{\sc ii}]$\lambda 7379$ emission.
In this process, UV photons excite Ni~{\sc ii} ions through permitted transitions to higher energy levels, followed by radiative cascades that can enhance the populations of the excited levels responsible for the forbidden-line emission. 
Unlike collisional excitation and de-excitation, continuum fluorescence could selectively enhance [Ni~{\sc ii}]$\lambda 7379$ and thus increase the [Ni~{\sc ii}]$\lambda 7379$/[Fe~{\sc ii}]$\lambda7155$ line ratio.

The contribution of continuum fluorescence can be constrained using the [Ni~{\sc ii}]$\lambda 7412$/$\lambda 7379$ line flux ratio.
The two transitions are [Ni~{\sc ii}]$\lambda 7379$ ($a\,^2F_{7/2} \rightarrow a\,^2D_{5/2}$)
and $\lambda 7412$ ($a\,^2F_{5/2} \rightarrow a\,^2D_{3/2}$), and both can be affected by UV fluorescence.
For optically thin emission, the line intensity is proportional to the population of the upper level multiplied by the corresponding Einstein $A$-coefficient and photon energy,
\begin{equation}
\frac{I(\lambda 7412)}{I(\lambda 7379)}=
\frac{n(^2F_{5/2})}{n(^2F_{7/2})}
\frac{A_{7412}}{A_{7379}}
\frac{\nu_{7412}}{\nu_{7379}},
\end{equation}
where $n(^2F_{5/2})/n(^2F_{7/2})$ can be modulated by fluorescence.
As reference, we first consider the population ratio of the two upper levels in the LTE,
\begin{equation}
\frac{n(^2F_{5/2})}{n(^2F_{7/2})}
=
\frac{g(^2F_{5/2})}{g(^2F_{7/2})}
\exp\left(-\frac{\Delta E}{kT_{\rm e}}\right)
=\frac{6}{8}\exp\left(-\frac{2080~{\rm K}}{T_{\rm e}}\right),
\end{equation}
where $g$ is the statistical weight and $\Delta E$ is the energy difference between the two levels.
We thus obtain the intensity ratio under the LTE as
\begin{equation}
R_{\rm LTE}
\equiv
\frac{I(\lambda 7412)}{I(\lambda 7379)}{\Big|}_{\rm LTE}= 0.584 \exp\left(-\frac{2080~{\rm K}}{T_{\rm e}}\right),
\end{equation}
where the transition probabilities are $A_{7379}= 0.23~{\rm s^{-1}}$ and $A_{7412}=0.18~{\rm s^{-1}}$.
For $T_{\rm e}\simeq 5000$--$8000~\K$, the predicted ratio ranges over $R_{\rm LTE}\simeq 0.386-0.451$.

In our LRD sample, [Ni~{\sc ii}]$\lambda7412$ is detected in \GLIMPSE\ with ${\rm S/N}=3.6$ and $\Delta{\rm BIC}=+11.0$, while its detection in \GN\ remains highly tentative (${\rm S/N}=2.3$ and $\Delta{\rm BIC}=+0.3$), and the emission line is not detected in the other sources.
From the fitted results, the estimated line flux ratios or their $3\sigma$ upper limits are $I(\lambda 7412)/I(\lambda 7379)=0.41^{+0.21}_{-0.18}$, $0.49^{+0.16}_{-0.13}$, $<0.93$, and $<0.34$ for \GN, \GLIMPSE, the G395M stacked spectrum, and \Egg, respectively.
Due to the low S/N, these line flux ratios do not provide strong constraints.
Nevertheless, these measurements and upper limits are consistent with the LTE predictions over the relevant range of electron temperatures.
Note that \Egg\ shows a relatively low upper limit of $<0.34$, slightly below the LTE values at $T_{\rm e}=5000$--$8000~\K$.
However, the [Ni~{\sc ii}]$\lambda7412$ non-detection with $\Delta{\rm BIC}=-1.4$ may be caused by the negative residuals surrounding $\sim 2\sigma$ positive residuals around $\lambda_{\rm rest}=7412\,\text{\AA}$, potentially leading to an underestimated upper limit.

This agreement supports the use of the LTE-based abundance conversion, although it does not directly establish that collisional excitation dominates the production of the two lines.
Indeed, a similar line ratio can also be produced by continuum fluorescence, even when the electron density 
is too low for collisional processes to establish LTE \cite{Lucy_1995,Bautista_1996}. 
\citet{Bautista_2006} performed detailed calculations of the Ni~{\sc ii} spectrum, including continuum fluorescence. 
They adopted a radiation temperature of $T_{\rm rad}=3.5 \times10^4~\K$ and electron temperatures of 
$T_{\rm e}=5000$, $7000$, and $10^4~\K$. 
Their Figure~4 shows the dependence of the combined line ratio $I(\lambda 6668+\lambda 7412)/I(\lambda 7379)
\simeq 1.6I(\lambda 7412)/I(\lambda 7379)$ on the geometrical dilution factor $w$, which parametrizes 
the intensity of the incident UV radiation field. 
The factor of 1.6 accounts for the contribution of the [Ni~{\sc ii}]$\lambda 6668$ line, which shares the same upper level as [Ni~{\sc ii}]$\lambda7412$. 
Their models show that the $I(\lambda 7412)/I(\lambda 7379)$ ratio increases with increasing $w$, reaches the observational upper limits at $w\sim 10^{-9.5}$, and eventually exceeds them in strong radiation limits.

We use this constraint to estimate the electron density above which collisional excitation dominates over continuum fluorescence in producing [Ni~{\sc ii}]$\lambda 7379$.
For this estimate, we adopt $T_{\rm e}=7000~\K$ and $T_{\rm rad}=2\times10^4~\K$, which better represents the radiation field expected in LRDs.
Using the relevant atomic data for Ni~{\sc ii} \cite{Bautista_2004}, we explicitly evaluate the rates of collisional excitation and continuum fluorescence together with the following radiative cascade \cite{Lucy_1995}.
The critical density where the two excitation effects become comparable is given by
\begin{equation}
n_{\rm cf}\simeq 1.5\times 10^6
\left(\frac{w}{10^{-9}}\right)~\cc.
\end{equation}
Taking $w=10^{-9}$ as a fiducial value, collisional excitation dominates over continuum fluorescence for $n_{\rm e}\gtrsim 1.5\times10^6~\cc$.
This threshold is consistent with the electron densities inferred from optical [Fe~{\sc ii}] emission in LRDs.
Photoionization modeling of GN-9771 by \citet{Torralba_2026} suggests that the emission arises from a warm layer with $n_{\rm e}\simeq 10^7$--$10^{8.5}~\cc$ and $T_{\rm e}\simeq 6000$--$7500~\K$.
These densities are well above the estimated threshold $n_{\rm cf}$, supporting the dominance of collisional excitation over continuum fluorescence in the [Ni~{\sc ii}]-emitting gas.
Therefore, the LTE-based [Fe~{\sc ii}]/[Ni~{\sc ii}] abundance
conversion is expected to remain valid under these physical conditions.

\subsection*{(iii) Dust depletion of iron and nickel}

Abundance measurements based on emission lines from ions probe only the gas-phase element abundance.
In the local interstellar medium (ISM), both iron and nickel are substantially depleted from the gas phase into dust grains.
Moreover, detailed analyses of emission lines from
[Fe~{\sc ii}], [Fe~{\sc iii}], [Ni~{\sc ii}], and [Ni~{\sc iii}]
have shown that nickel tends to be more strongly depleted than iron
in environments with efficient dust depletion.
This suggests that the gas-phase [Ni/Fe] abundance ratio decreases with increasing depletion \cite{Jenkins_2009,Delgado-Inglada_2016}.

The nuclear environments of LRDs are likely different from those of the local ISM, and the local depletion patterns cannot be directly applied to LRDs.
Nevertheless, if nickel is more strongly depleted than iron in LRDs, the intrinsic [Ni/Fe] abundance ratio would be higher than the gas-phase value inferred from the [Ni~{\sc ii}]$\lambda 7379$/[Fe~{\sc ii}]$\lambda 7155$ line flux ratio.
In this case, our abundance estimates would represent lower limits on the intrinsic [Ni/Fe] ratio.

\subsection*{Fe~{\sc ii}/Mg~{\sc ii} vs. [Fe/Mg] for AGNs}
\label{sec:app_femg}

The flux ratio of Fe~{\sc ii}(UV)/Mg~{\sc ii} is widely used as an indicator of chemical enrichment in AGNs.
However, its interpretation is not straightforward, as the ratio depends not only on the [Fe/Mg] abundance ratio but also on the AGN ionizing spectrum, gas density, microturbulence, and the atomic data adopted for Fe~{\sc ii} lines \cite{Verner_2003,Baldwin_2004,Sarkar_2021}.
Detailed photoionization calculations generally predict that the Fe~{\sc ii}/Mg~{\sc ii} flux ratio depends weakly on [Fe/Mg] because both line spectra are strongly saturated owing to their large optical depths (e.g., \cite{Verner_2003}). 
For instance, the fiducial model of \citet{Sarkar_2021} suggests a scaling of Fe~{\sc ii}/Mg~{\sc ii}$~\propto {\rm [Fe/Mg]}^{0.2}$ (see below).
Therefore, even modest variations and measurement errors in the observed line flux ratio lead to substantial differences in the inferred abundance ratio.

The rest-frame UV emission of LRDs is generally faint, making individual measurements of Fe~{\sc ii}(UV) and Mg~{\sc ii} emission challenging.
Thus, such measurements are currently limited to a few bright or gravitationally lensed sources, as well as deep observations and stacked spectra.
The Fe~{\sc ii}/Mg~{\sc ii} flux ratios measured from JWST/NIRSpec PRISM stacks are $\sim 8$--$12$ \cite{Ando_2026,Perez-Gonzalez_2026}, comparable to or higher than those observed in quasars \cite{Schindler_2020,Jiang_2024}.
For individual LRDs, the ratio has been reported only for A2744-45924 with a value of $\sim 10$ \cite{Labbe_2024b}, while Mg~{\sc ii} is either undetected or poorly constrained in other sources.
The Fe~{\sc ii}(UV) equivalent widths (EWs) measured for several LRDs with high S/N range from several tens to a few hundred Angstroms \cite{Labbe_2024b, Tang_2026}, 
comparable to those of quasars and AGNs typically with ${\rm EW}_{\rm FeII(UV)}\sim 10^{1.8}$--$10^{2.2}~{\rm \AA}$ \cite{Sameshima_2017}.
Therefore, despite the limited number of individual detections, 
these similarities may point to common properties of the chemical enrichment and physical conditions in the Fe~{\sc ii}-emitting gas in these two populations.

\begin{figure*}[ht]
\centering
\includegraphics[width=0.8\textwidth]{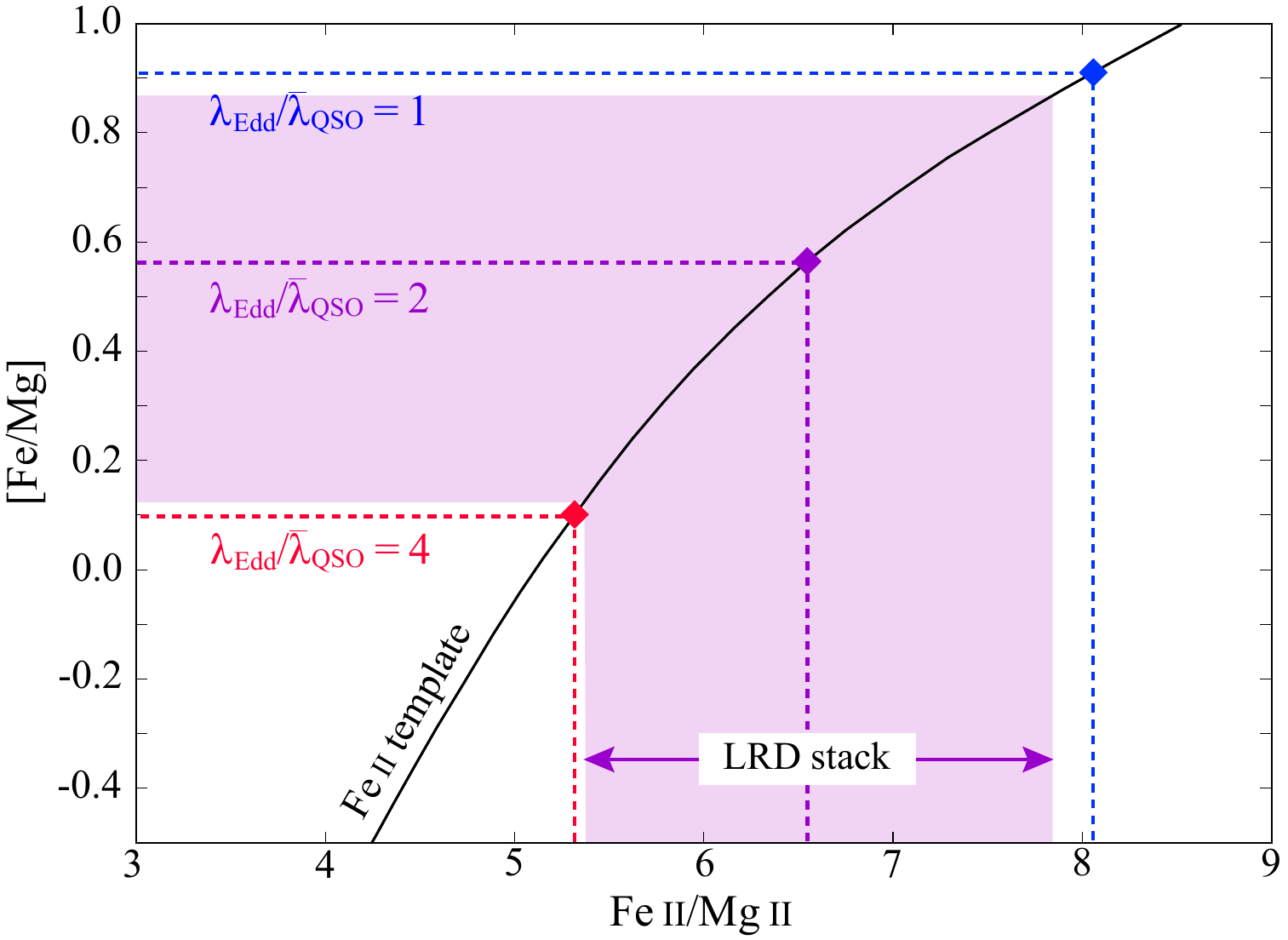}
\vspace{2mm}
\caption{Relation between the Fe~{\sc ii}/Mg~{\sc ii} flux ratio and the [Fe/Mg] abundance ratio (solid curve),
adopted in this work \cite{Sarkar_2021}.
The flux ratio is adopted from the median value inferred from the PRISM stacking spectrum of LRDs \cite{Ando_2026}, 
with the Mg~{\sc ii} flux corrected based on the Eddington ratio (filled symbols) \cite{Sameshima_2017}, 
assuming $\lambda_{\rm Edd}/\bar \lambda_{\rm QSO}=1.0$ (no correction), $2.0$, and $4.0$.
The shaded region presents the measurement uncertainty of the flux ratio for $\lambda_{\rm Edd}/\bar \lambda_{\rm QSO}=2.0$.
}
\label{fig:FeMg_conv}
\end{figure*}

Here, we adopt the conversion relation computed by \citet{Sarkar_2021}, which incorporates updated iron atomic data 
and provides detailed iron-emission models for AGNs.
For comparison with the LRD observations, we use the integrated Fe~{\sc ii} emission over $2200-3090~{\rm \AA}$ relative to Mg~{\sc ii}~$\lambda 2798$ (see Figure~\ref{fig:FeMg_conv}).
We fit their computed relation with a third-order polynomial,
\begin{equation}
    \log({\rm Fe~II}/{\rm Mg~II}) \simeq \sum_{j=0}^3 \alpha_j ([{\rm Fe/Mg}])^j,
\end{equation}
where $\alpha_0=0.708133$, $\alpha_1 =0.166938$, $\alpha_2 =0.0277279$, and $\alpha_3 =0.0295979$.
The inverse relation is fitted with a second-order polynomial,
\begin{equation}
[{\rm Fe/Mg}] = \sum_{j=0}^2 \beta_j \{\log({\rm Fe~II}/{\rm Mg~II})\}^j,
\end{equation}
where $\beta_0=-5.95994$, $\beta_1=11.3129$, and $\beta_2=-4.09541$.
These fits are valid over $-1\leq [{\rm Fe/Mg}]\leq1$, corresponding to
$3.5 \lesssim {\rm Fe}$~{\sc ii}/Mg~{\sc ii }$\lesssim 8.5$.
The fractional deviations of the fitting functions from the model data are $\lesssim10\%$ for the entire fitted range.

Empirically, the EW of Mg~{\sc ii} decreases with increasing Eddington ratios.
This trend may contribute to the low EWs of Mg~{\sc ii} emission observed in LRDs if they are powered by rapidly accreting black holes, and thus affect the interpretation of their chemical abundances.
Following the correction proposed by \citet{Sameshima_2017}, we scale the Mg~{\sc ii} emission strength by $(\lambda_{\rm Edd}/\bar\lambda_{\rm QSO})^{0.3}$ to compensate for its dependence on the Eddington ratio, where $\bar \lambda_{\rm QSO}=10^{-0.55}$ is the mean Eddington ratio of their $\sim 17,000$ quasar sample selected from the SDSS Data Release 7. 
This correction substantially tightens the empirical correlation between EWs of Fe~{\sc ii} and Mg~{\sc ii}.
In this study, we therefore adopt the corrected Mg~{\sc ii} strength when estimating the Fe~{\sc ii}/Mg~{\sc ii} ratio.

The PRISM stack spectrum of $\simeq 100$ spectroscopically confirmed LRDs shows an observed Fe~{\sc ii}/Mg~{\sc ii} flux ratio of $\simeq 8.06$ \citep{Ando_2026}.
The ratio tends to be higher in LRDs with redder UV slopes or larger optical-to-UV continuum luminosity ratios \citep{Perez-Gonzalez_2026,Ando_2026}.
Applying the Eddington-ratio correction discussed above, we consider three representative values of $\lambda_{\rm Edd}/\bar \lambda_{\rm QSO}=2.0$ and $4.0$ for LRDs, which yield corrected flux ratios of Fe~{\sc ii}/Mg~{\sc ii} $\simeq 6.55$ and $5.32$, respectively.
The corresponding abundance ratios are $[{\rm Fe/Mg}]\simeq 0.56$ and $0.10$, while the non-corrected value remains as high as $[{\rm Fe/Mg}]\simeq 0.91$
(see Figure~\ref{fig:FeMg_conv}).

Although the quantitative estimate of [Fe/Mg] is subject to substantial uncertainties, the inferred abundance ratio robustly suggests ${\rm [Fe/Mg]}>0$. 
We therefore conservatively adopt ${\rm [Fe/Mg]}>0$ as a lower bound in the main text and Figures~\ref{fig:FeMgNi_evo} and \ref{fig:tau_dep}.
As discussed in the main text, this constraint together with the measured [Ni/Fe] ratio provides strong evidence for a significant contribution from Type~Ia SNe, without requiring a precise determination of [Fe/Mg].

\newpage

\section*{Extended Data}

\begin{table}[h]
\centering
\caption{
The spectral fitting results for three individual LRDs and the G395M stacked spectrum.
Integrated line fluxes $F_{\rm line}$ are given in arbitrary units for the G395M stack and $10^{-18}\,\mathrm{erg\,s^{-1}\,cm^{-2}}$ for the individual LRD spectra.
Intrinsic FWHMs are given in $\mathrm{km\,s^{-1}}$.
The BIC improvement is defined as $\Delta\mathrm{BIC}=\mathrm{BIC}_{\rm without}-\mathrm{BIC}_{\rm with}$.
}
\label{tab:line_fitting_shared}
\renewcommand{\arraystretch}{1.0}
\setlength{\tabcolsep}{2pt}
\footnotesize
\begin{tabular}{llcccc}
\hline\hline
& & \GN & \GLIMPSE & G395M stack & \Egg \\
\hline
\multicolumn{2}{l}{R.A. (deg)} & 189.06458 & 342.200792 & -- & 156.37622 \\
\multicolumn{2}{l}{Decl. (deg)} & 62.27382 & -44.543661 & -- & 14.03586 \\
\multicolumn{2}{l}{Redshift} & 2.26 & 3.501 & $4<z<6$ & 0.1007 \\
\hline
\multirow{2}{*}{\shortstack[l]{He\,{\sc i}$\lambda7065$ (narrow)\\$(7065.28\,{\rm \AA})$}}
& $F_{\rm line}$ & $4.20^{+0.24}_{-0.25}$ & $1.71^{+0.08}_{-0.09}$ & $4.74^{+0.35}_{-0.33}$ & $317.32^{+5.44}_{-5.56}$ \\
& $\Delta{\rm BIC}$ & $+293.1$ & $+297.8$ & $+215.6$ & $+4701.0$ \\
\hline
\multirow{3}{*}{\shortstack[l]{He\,{\sc i}$\lambda7065$ (broad)\\$(7065.28\,{\rm \AA})$}}
& $F_{\rm line}$ & $6.83^{+0.65}_{-0.64}$ & $1.70^{+0.15}_{-0.14}$ & $13.26^{+0.74}_{-0.73}$ & $108.22^{+9.25}_{-9.53}$ \\
& FWHM & $2889.6^{+296.5}_{-194.5}$ & $2496.0^{+180.3}_{-141.3}$ & $2684.8^{+167.8}_{-152.3}$ & $1004.1^{+7.7}_{-3.1}$ \\
& $\Delta{\rm BIC}$ & $+143.6$ & $+136.4$ & $+356.0$ & $+131.0$ \\
\hline
\multirow{2}{*}{\shortstack[l]{[Ar\,{\sc iii}]$\lambda7136$\\$(7135.78\,{\rm \AA})$}}
& $F_{\rm line}$ & $1.39^{+0.16}_{-0.15}$ & $0.31^{+0.03}_{-0.03}$ & $2.32^{+0.23}_{-0.22}$ & $112.55^{+5.32}_{-5.01}$ \\
& $\Delta{\rm BIC}$ & $+72.0$ & $+128.0$ & $+124.9$ & $+623.9$ \\
\hline
\multirow{2}{*}{\shortstack[l]{\textbf{[Fe\,{\sc ii}]}$\bm{\lambda7155}$\\$(7155.16\,{\rm \AA})$}}
& $F_{\rm line}$ & $1.39^{+0.16}_{-0.15}$ & $0.34^{+0.03}_{-0.03}$ & $2.03^{+0.22}_{-0.23}$ & $117.54^{+3.67}_{-4.14}$ \\
& $\Delta{\rm BIC}$ & $+86.0$ & $+156.9$ & $+100.5$ & $+1113.5$ \\
\hline
\multirow{2}{*}{\shortstack[l]{[Fe\,{\sc ii}]$\lambda7172$\\$(7172.00\,{\rm \AA})$}}
& $F_{\rm line}$ & $0.69^{+0.14}_{-0.15}$ & $0.06^{+0.03}_{-0.03}$ & $1.05^{+0.19}_{-0.19}$ & $43.50^{+3.82}_{-3.63}$ \\
& $\Delta{\rm BIC}$ & $+19.9$ & $+1.4$ & $+25.6$ & $+160.7$ \\
\hline
\multirow{3}{*}{\shortstack[l]{He\,{\sc i}$\lambda7281$ (broad)\\$(7281.35\,{\rm \AA})$}}
& $F_{\rm line}$ & $12.67^{+0.96}_{-0.86}$ & $1.51^{+0.13}_{-0.12}$ & $10.94^{+1.05}_{-1.02}$ & $357.69^{+11.55}_{-11.83}$ \\
& FWHM & $4581.4^{+295.1}_{-286.2}$ & $3093.9^{+214.7}_{-170.3}$ & $3822.5^{+392.6}_{-338.7}$ & $1217.9^{+55.0}_{-38.1}$ \\
& $\Delta{\rm BIC}$ & $+150.2$ & $+169.0$ & $+58.9$ & $+1129.3$ \\
\hline
\multirow{2}{*}{\shortstack[l]{[Ca\,{\sc ii}]$\lambda7291$\\$(7291.47\,{\rm \AA})$}}
& $F_{\rm line}$ & $<0.44$ & $0.13^{+0.03}_{-0.03}$ & $<0.68$ & $179.86^{+6.62}_{-6.23}$ \\
& $\Delta{\rm BIC}$ & $-5.5$ & $+9.4$ & $-5.8$ & $+957.3$ \\
\hline
\multirow{3}{*}{\shortstack[l]{[O\,{\sc ii}]+[Ca\,{\sc ii}]\\$(7318-7330\,{\rm \AA})$}}
& $F_{\rm line}$ & $1.93^{+0.23}_{-0.24}$ & $0.54^{+0.05}_{-0.05}$ & $1.69^{+0.28}_{-0.25}$ & $404.35^{+7.48}_{-7.53}$ \\
& FWHM & $511.1^{+60.9}_{-37.7}$ & $758.1^{+71.2}_{-50.1}$ & $437.6^{+84.7}_{-50.3}$ & $553.8^{+9.0}_{-9.4}$ \\
& $\Delta{\rm BIC}$ & $+79.5$ & $+162.5$ & $+53.3$ & $+2940.5$ \\
\hline
\multirow{2}{*}{\shortstack[l]{\textbf{[Ni\,{\sc ii}]}$\bm{\lambda7378}$\\$(7377.83\,{\rm \AA})$}}
& $F_{\rm line}$ & $0.76^{+0.15}_{-0.15}$ & $0.25^{+0.03}_{-0.03}$ & $1.25^{+0.20}_{-0.20}$ & $66.13^{+3.43}_{-3.60}$ \\
& $\Delta{\rm BIC}$ & $+24.2$ & $+88.6$ & $+32.1$ & $+408.2$ \\
\hline
\multirow{2}{*}{\shortstack[l]{[Fe\,{\sc ii}]$\lambda7388$\\$(7388.16\,{\rm \AA})$}}
& $F_{\rm line}$ & $<0.74$ & $<0.10$ & $<0.41$ & $25.67^{+3.60}_{-3.68}$ \\
& $\Delta{\rm BIC}$ & $-1.0$ & $-5.3$ & $-5.8$ & $+53.2$ \\
\hline
\multirow{2}{*}{\shortstack[l]{[Ni\,{\sc ii}]$\lambda7412$\\$(7411.61\,{\rm \AA})$}}
& $F_{\rm line}$ & $0.32^{+0.14}_{-0.14}$ & $0.12^{+0.04}_{-0.03}$ & $<0.61$ & $<18.83$ \\
& $\Delta{\rm BIC}$ & $+0.3$ & $+11.0$ & $-5.8$ & $-1.4$ \\
\hline
\multirow{2}{*}{\shortstack[l]{[Fe\,{\sc ii}]$\lambda7453$\\$(7452.54\,{\rm \AA})$}}
& $F_{\rm line}$ & $<0.45$ & $0.07^{+0.03}_{-0.03}$ & $<0.84$ & $46.37^{+3.68}_{-3.62}$ \\
& $\Delta{\rm BIC}$ & $-5.5$ & $+0.6$ & $-4.4$ & $+181.4$ \\
\hline
\multicolumn{2}{l}{$\chi^2_\nu$} & $1.50$ & $1.84$ & $1.48$ & $3.26$ \\
\multicolumn{2}{l}{$I(\lambda7388)/I(\lambda7172)^{({\rm a})}$} & $<3.05$ & $<59.00$ & $<0.87$ & $0.59^{+0.10}_{-0.09}$ \\
\multicolumn{2}{l}{$I(\lambda7453)/I(\lambda7155)^{({\rm b})}$} & $<0.48$ & $0.21^{+0.09}_{-0.10}$ & $<0.63$ & $0.39^{+0.03}_{-0.03}$ \\
\multicolumn{2}{l}{$I(\lambda7412)/I(\lambda7378)$} & $0.41^{+0.21}_{-0.18}$ & $0.49^{+0.16}_{-0.13}$ & $<0.93$ & $<0.34$ \\
\multicolumn{2}{l}{$r=I(\lambda7378)/I(\lambda7155)$} & $0.55^{+0.13}_{-0.12}$ & $0.74^{+0.11}_{-0.10}$ & $0.62^{+0.13}_{-0.11}$ & $0.56^{+0.03}_{-0.03}$ \\
\multicolumn{2}{l}{$\mathrm{[Ni/Fe]}^{({\rm c})}$} & $0.117^{+0.090}_{-0.104}$ & $0.249^{+0.059}_{-0.063}$ & $0.169^{+0.081}_{-0.086}$ & $0.128^{+0.026}_{-0.028}$ \\
\hline\hline
\end{tabular}

\vspace{4pt}
\begin{tablenotes}[flushleft]
\footnotesize
\item[(a)] The theoretical [Fe\,{\sc ii}] $I(\lambda7388)/I(\lambda7172)$ ratio is $0.74$.
\item[(b)] The theoretical [Fe\,{\sc ii}] $I(\lambda7453)/I(\lambda7155)$ ratio is $0.31$.
\item[(c)] $\mathrm{[Ni/Fe]}=\log_{10}r+0.377$, assuming $T_{\rm e}=7000\,\mathrm{K}$.
\end{tablenotes}
\end{table}

\begin{table}[h]
\centering
\caption{
Same as Table~\ref{tab:line_fitting_shared}, but with fixing the flux ratios of the two [Fe~{\sc ii}] line pairs to their theoretical values derived in Equations~(\ref{eq:7388_7122}) and (\ref{eq:7453_7155}).
}
\label{tab:line_fitting_theory}
\renewcommand{\arraystretch}{1.0}
\setlength{\tabcolsep}{2pt}
\footnotesize
\begin{tabular}{llcccc}
\hline\hline
& & \GN & \GLIMPSE & G395M stack & \Egg \\
\hline
\multicolumn{2}{l}{R.A. (deg)} & 189.06458 & 342.200792 & -- & 156.37622 \\
\multicolumn{2}{l}{Decl. (deg)} & 62.27382 & -44.543661 & -- & 14.03586 \\
\multicolumn{2}{l}{Redshift} & 2.26 & 3.501 & $4<z<6$ & 0.1007 \\
\hline
\multirow{2}{*}{\shortstack[l]{He\,{\sc i}$\lambda7065$ (narrow)\\$(7065.28\,{\rm \AA})$}}
& $F_{\rm line}$ & $4.17^{+0.25}_{-0.24}$ & $1.70^{+0.08}_{-0.07}$ & $4.63^{+0.34}_{-0.33}$ & $317.22^{+5.89}_{-5.82}$ \\
& $\Delta{\rm BIC}$ & $+297.6$ & $+297.3$ & $+217.6$ & $+4703.2$ \\
\hline
\multirow{3}{*}{\shortstack[l]{He\,{\sc i}$\lambda7065$ (broad)\\$(7065.28\,{\rm \AA})$}}
& $F_{\rm line}$ & $6.96^{+0.67}_{-0.63}$ & $1.69^{+0.15}_{-0.16}$ & $13.34^{+0.73}_{-0.75}$ & $107.62^{+9.87}_{-9.87}$ \\
& FWHM & $2940.4^{+348.7}_{-275.9}$ & $2486.8^{+191.0}_{-159.8}$ & $2647.5^{+168.3}_{-147.4}$ & $1008.3^{+16.0}_{-6.3}$ \\
& $\Delta{\rm BIC}$ & $+149.4$ & $+133.9$ & $+356.8$ & $+130.8$ \\
\hline
\multirow{2}{*}{\shortstack[l]{[Ar\,{\sc iii}]$\lambda7136$\\$(7135.78\,{\rm \AA})$}}
& $F_{\rm line}$ & $1.39^{+0.16}_{-0.15}$ & $0.30^{+0.03}_{-0.03}$ & $2.26^{+0.24}_{-0.23}$ & $112.20^{+4.75}_{-5.02}$ \\
& $\Delta{\rm BIC}$ & $+67.3$ & $+126.3$ & $+122.1$ & $+624.1$ \\
\hline
\multirow{2}{*}{\shortstack[l]{\textbf{[Fe\,{\sc ii}]}$\bm{\lambda7155}$\\$(7155.16\,{\rm \AA})$}}
& $F_{\rm line}$ & $1.24^{+0.15}_{-0.15}$ & $0.33^{+0.03}_{-0.03}$ & $1.87^{+0.21}_{-0.21}$ & $120.69^{+3.75}_{-3.69}$ \\
& $\Delta{\rm BIC}$ & $+74.2$ & $+160.2$ & $+97.4$ & $+1282.1$ \\
\hline
\multirow{2}{*}{\shortstack[l]{[Fe\,{\sc ii}]$\lambda7172$\\$(7172.00\,{\rm \AA})$}}
& $F_{\rm line}$ & $0.59^{+0.13}_{-0.12}$ & $0.05^{+0.02}_{-0.02}$ & $0.54^{+0.16}_{-0.16}$ & $39.99^{+2.98}_{-2.90}$ \\
& $\Delta{\rm BIC}$ & $+22.6$ & $-0.0$ & $+7.9$ & $+213.3$ \\
\hline
\multirow{3}{*}{\shortstack[l]{He\,{\sc i}$\lambda7281$ (broad)\\$(7281.35\,{\rm \AA})$}}
& $F_{\rm line}$ & $12.66^{+0.88}_{-0.86}$ & $1.52^{+0.13}_{-0.13}$ & $11.29^{+1.12}_{-1.07}$ & $358.07^{+12.54}_{-11.81}$ \\
& FWHM & $4447.2^{+292.1}_{-271.1}$ & $3077.0^{+206.9}_{-232.3}$ & $3922.7^{+512.8}_{-331.2}$ & $1212.7^{+77.7}_{-41.9}$ \\
& $\Delta{\rm BIC}$ & $+151.9$ & $+170.9$ & $+59.0$ & $+1126.8$ \\
\hline
\multirow{2}{*}{\shortstack[l]{[Ca\,{\sc ii}]$\lambda7291$\\$(7291.47\,{\rm \AA})$}}
& $F_{\rm line}$ & $<0.43$ & $0.13^{+0.04}_{-0.04}$ & $<0.66$ & $179.28^{+7.33}_{-6.74}$ \\
& $\Delta{\rm BIC}$ & $-5.5$ & $+9.6$ & $-5.8$ & $+957.0$ \\
\hline
\multirow{3}{*}{\shortstack[l]{[O\,{\sc ii}]+[Ca\,{\sc ii}]\\$(7318-7330\,{\rm \AA})$}}
& $F_{\rm line}$ & $1.92^{+0.25}_{-0.25}$ & $0.54^{+0.05}_{-0.05}$ & $1.73^{+0.29}_{-0.26}$ & $403.18^{+7.30}_{-7.98}$ \\
& FWHM & $508.4^{+60.4}_{-51.7}$ & $756.3^{+59.1}_{-44.8}$ & $442.2^{+97.3}_{-44.0}$ & $553.8^{+9.8}_{-10.9}$ \\
& $\Delta{\rm BIC}$ & $+80.7$ & $+163.4$ & $+53.6$ & $+2943.2$ \\
\hline
\multirow{2}{*}{\shortstack[l]{\textbf{[Ni\,{\sc ii}]}$\bm{\lambda7378}$\\$(7377.83\,{\rm \AA})$}}
& $F_{\rm line}$ & $0.76^{+0.14}_{-0.15}$ & $0.24^{+0.03}_{-0.03}$ & $1.12^{+0.21}_{-0.20}$ & $66.21^{+3.61}_{-3.52}$ \\
& $\Delta{\rm BIC}$ & $+24.8$ & $+84.8$ & $+27.1$ & $+406.5$ \\
\hline
\multirow{2}{*}{\shortstack[l]{[Fe\,{\sc ii}]$\lambda7388$\\$(7388.16\,{\rm \AA})$}}
& $F_{\rm line}$ & $0.43^{+0.10}_{-0.09}$ & $0.04^{+0.02}_{-0.02}$ & $0.40^{+0.12}_{-0.12}$ & $29.59^{+2.20}_{-2.14}$ \\
& $\Delta{\rm BIC}$ & $+22.6$ & $-0.0$ & $+7.9$ & $+213.3$ \\
\hline
\multirow{2}{*}{\shortstack[l]{[Ni\,{\sc ii}]$\lambda7412$\\$(7411.61\,{\rm \AA})$}}
& $F_{\rm line}$ & $0.34^{+0.14}_{-0.14}$ & $0.12^{+0.03}_{-0.03}$ & $<0.68$ & $<18.53$ \\
& $\Delta{\rm BIC}$ & $+1.5$ & $+11.6$ & $-5.8$ & $-1.5$ \\
\hline
\multirow{2}{*}{\shortstack[l]{[Fe\,{\sc ii}]$\lambda7453$\\$(7452.54\,{\rm \AA})$}}
& $F_{\rm line}$ & $0.38^{+0.05}_{-0.05}$ & $0.10^{+0.01}_{-0.01}$ & $0.58^{+0.06}_{-0.07}$ & $37.41^{+1.16}_{-1.14}$ \\
& $\Delta{\rm BIC}$ & $+74.2$ & $+160.2$ & $+97.4$ & $+1282.1$ \\
\hline
\multicolumn{2}{l}{$\chi^2_\nu$} & $1.54$ & $1.85$ & $1.54$ & $3.26$ \\
\multicolumn{2}{l}{$I(\lambda7412)/I(\lambda7378)$} & $0.45^{+0.21}_{-0.19}$ & $0.51^{+0.14}_{-0.14}$ & $<1.34$ & $<0.34$ \\
\multicolumn{2}{l}{$r=I(\lambda7378)/I(\lambda7155)$} & $0.61^{+0.14}_{-0.13}$ & $0.74^{+0.11}_{-0.10}$ & $0.60^{+0.15}_{-0.12}$ & $0.55^{+0.03}_{-0.03}$ \\
\multicolumn{2}{l}{$\mathrm{[Ni/Fe]}^{({\rm a})}$} & $0.163^{+0.090}_{-0.105}$ & $0.247^{+0.060}_{-0.063}$ & $0.156^{+0.095}_{-0.100}$ & $0.116^{+0.027}_{-0.027}$ \\
\hline\hline
\end{tabular}

\vspace{4pt}
\begin{tablenotes}[flushleft]
\footnotesize
\item[(a)] $\mathrm{[Ni/Fe]}=\log_{10}r+0.377$, assuming $T_{\rm e}=7000\,\mathrm{K}$.
\end{tablenotes}
\end{table}

\end{document}